\documentclass[11pt]{article}
\ifdefined\pdfminorversion\pdfminorversion=7\relax\fi

\usepackage[margin=1in]{geometry}
\usepackage[T1]{fontenc}
\usepackage[utf8]{inputenc}
\usepackage{amsmath}
\usepackage{newtxtext,newtxmath}
\usepackage{microtype}
\usepackage{graphicx}
\usepackage{booktabs}
\usepackage{multirow}
\usepackage{xspace}
\usepackage{algorithm}
\usepackage{algpseudocode}
\usepackage{xcolor}
\usepackage{enumitem}
\usepackage{caption}
\usepackage{longtable}
\usepackage{tabularx}
\usepackage[section]{placeins}
\usepackage[numbers,sort&compress]{natbib}
\usepackage[colorlinks=true,linkcolor=blue!50!black,citecolor=blue!50!black,urlcolor=blue!50!black]{hyperref}
\usepackage[capitalize,nameinlink]{cleveref}

\newcommand{\sz}{\textsc{SwarmZoo}\xspace}
\newcommand{\szb}{\textsc{SwarmZoo-Bench}\xspace}
\newcommand{\meth}[1]{\textsf{#1}}
\newcommand{\code}[1]{\texttt{#1}}
\newcommand{\att}{ATT\xspace}
\newcommand{\envn}[1]{\textsc{#1}\xspace}
\newcommand{\Order}{\envn{Order}}
\newcommand{\Route}{\envn{Route}}
\newcommand{\Share}{\envn{Share}}
\newcommand{\Bound}{\envn{Bound}}
\newcommand{\Contend}{\envn{Contend}}
\newcommand{\BoundF}{\envn{Bound+Fail}}
\newcommand{\ContendF}{\envn{Contend+Fail}}
\newcommand{\Partial}{\envn{Partial}}
\newcommand{\Owners}{\envn{Owners}}
\newcommand{\vid}[1]{\texttt{v#1}}

\title{\textbf{SwarmZoo: A Diagnostic Benchmark for\\Multi-Agent HPC Job Scheduling}}
\author{Hongwei Jin \qquad Krishnan Raghavan\\[2pt]
\small Mathematics and Computer Science Division\\
\small Argonne National Laboratory\\
\small Lemont, IL, USA\\
\small \texttt{\{jinh, kraghavan\}@anl.gov}}
\date{}

\begin{document}
\maketitle

\begin{abstract}
Several dispatchers can shorten a job's turnaround time by choosing what to run, where to run it, or how to avoid competing for the same job. An aggregate score cannot distinguish these effects.
We introduce \sz, nine PettingZoo environments that add one mechanism at a time: job ordering, heterogeneous routing, simultaneous dispatch, owned and shared clusters, failures, partial visibility, and self-interested job ownership.
The environments share a simulation core with a configurable conflict resolver. Tests compare rewards when failures are disabled and observations and masks when full visibility is restored under matched settings.
\szb compares heuristics, a decentralized coordination protocol, multi-agent reinforcement learning (MARL), and zero-shot large language model (LLM) agents. It records what each method can observe and replays time-limited solver schedules as references.
Identical deterministic dispatchers can lose to random choice because they keep claiming the same job, both on synthetic workloads and on three replayed Parallel Workloads Archive traces.
Arbitration accounts for most of the protocol's gain on four shared clusters at moderate load. Under congestion, how agents rank job--cluster pairs also matters.
Whether hiding part of the queue helps an uncoordinated rule depends on how correlated its agents' choices are.
On all seven multi-agent workloads, two PPO variants have mean turnaround within about 0.6 ticks of random choice. Five times as much training on two workloads does not lower their final sampled means. Three locally served LLMs have higher turnaround than random on both workloads tested and take 0.2--7.6 seconds per tick in a separate latency test.
\sz is a reproducible testbed for locating which mechanism drives a scheduling gain and where learning could add value.
\end{abstract}

\section{Introduction}
\label{sec:intro}

A high-performance computing (HPC) facility may present one queue to its users even when several dispatchers place work.
Project-level agents, workflow engines, meta-schedulers, and site policies all place work on partitions with different CPU, GPU, memory, and node capacities.
Their decisions interact: two dispatchers may claim the same job, individually legal placements may jointly exceed capacity, and what one owner can see may be hidden from another.
Which job to run is therefore coupled to where it runs, who else is acting, and what they observe.

Much work on reinforcement learning (RL) for HPC and cluster scheduling models a single allocator~\cite{mao2016deeprm,mao2019decima,zhang2020rlscheduler,fan2021dras,wang2025hierarchical}.
Multi-agent suites such as PettingZoo~\cite{terry2021pettingzoo}, SMAC~\cite{samvelyan2019smac}, MPE~\cite{lowe2017maddpg}, and Melting Pot~\cite{leibo2021meltingpot} standardize cooperative and mixed-motive learning, yet none has the structure of scheduling: indivisible jobs, multi-dimensional capacity, non-preemptive execution, and an action mask that changes every tick.
The two communities also choose different baselines.
Scheduling papers compare against queueing rules, and MARL papers compare learning algorithms with one another.
A learned scheduler may then be measured against a weak rule, while a scheduling study may never check whether several copies of its rule get in each other's way.
Either way, a reported gain may come from better job choice, better placement, more information, or simply not picking the same job as another dispatcher.
A useful benchmark should separate these sources and should compare learning with what an operator could deploy instead: a good rule, a small coordination protocol, or an off-the-shelf optimizer.

\paragraph{Why a simulator with synthetic workloads.}
Changing a production scheduler for an experiment poses security and reliability risks and can delay users' jobs.
\sz therefore simulates the facility.
Its workloads are synthetic and seed-controlled, which lets us change one factor at a time (load, visibility, failures, ownership) while every method sees the same job stream.
We check that the main contention findings carry over to recorded workloads by replaying three public traces (\cref{sec:traces}).

\paragraph{Contributions.}
We propose no new scheduling algorithm; rules, protocols, planners, learners, and LLM agents are all subjects of measurement.
\begin{enumerate}[leftmargin=*,itemsep=2pt]
  \item \textbf{A diagnostic environment family (\cref{sec:swarmzoo}).} Nine PettingZoo \code{ParallelEnv} environments vary dispatcher and cluster structure, failures, observability, communication, and ownership through one interface.
  \item \textbf{A shared, tested simulation core (\cref{sec:core}).} One module defines jobs, resources, conflict resolution, observations, rewards, and random streams. Tests compare specific outputs against those of a base environment when an extension is disabled.
  \item \textbf{An evaluation protocol and a diagnostic study (\cref{sec:protocol,sec:results}).} \szb compares heuristics, a coordination protocol, CP-SAT references, MARL, and LLM agents on paired seeds under explicit information tiers, and stress-tests the findings across load, runtime-estimate noise, agent crashes, scale, conflict rules, and real traces.
\end{enumerate}

\section{Related Work}
\label{sec:related}

\paragraph{Learning for HPC and cluster scheduling.}
Single-allocator learning schedulers include DeepRM, Decima, RLScheduler, DRAS, and hierarchical RL for job selection and allocation~\cite{mao2016deeprm,mao2019decima,zhang2020rlscheduler,fan2021dras,wang2025hierarchical}.
HPC batch scheduling studies use Parallel Workloads Archive traces~\cite{feitelson2014pwa} and baselines such as first-come-first-served (FCFS), shortest-job-first (SJF), and EASY backfilling~\cite{lifka1995easy}. Other resource-management approaches include Slurm, dominant-resource fairness, and Tetris-style packing~\cite{yoo2003slurm,ghodsi2011drf,grandl2014tetris}.
User runtime estimates in these traces are known to be inaccurate~\cite{mualem2001utilization,tsafrir2007backfilling}.
MARL has been applied to job shops, grids, and machine-learning clusters~\cite{wang2022jobshop,wu2018gossip,zhao2022mlcluster}; Jadhav et al.~\cite{jadhav2025llm} study LLM reasoning for a single HPC scheduler.
Strategic scheduling relaxes the single-allocator assumption~\cite{anandanarayanan2025truthful,lee2026fair} but provides no shared environment.
We are not aware of a common multi-dispatcher HPC testbed with controls for contention, information, and ownership.
The goal of \sz is therefore to support research in this less explored setting, reusing the rules, workloads, and metrics of single-allocator work so that the two lines can be compared.

\paragraph{Multi-agent benchmarks.}
PettingZoo~\cite{terry2021pettingzoo} and suites such as MPE, SMAC/SMACv2, GRF, Melting Pot, MOSMAC, and JaxMARL standardize multi-agent interaction and algorithm comparison~\cite{lowe2017maddpg,samvelyan2019smac,ellis2023smacv2,kurach2020grf,leibo2021meltingpot,geng2025mosmac,rutherford2024jaxmarl,papoudakis2021benchmarking,liang2018rllib,bou2024torchrl,bettini2024benchmarl}.
Their state and action structures differ from non-preemptive scheduling under changing legality masks, coupled resources, and conflicts that appear only after simultaneous actions combine.
\Cref{tab:related-comparison} compares their domains and decision makers.

\begin{table}[tbp]
\centering
\small
\caption{Scope of neighboring benchmarks and scheduling environments.}
\label{tab:related-comparison}
\setlength{\tabcolsep}{4pt}
\renewcommand{\arraystretch}{1.1}
\newcolumntype{L}[1]{>{\raggedright\arraybackslash}p{#1}}
\begin{tabularx}{\linewidth}{@{}L{2.6cm}L{2.25cm}l L{2.9cm}L{2.2cm}>{\raggedright\arraybackslash}X@{}}
\toprule
Line of work & Domain & Decision makers & Constraints & Interactions & Evaluation \\
\midrule
DeepRM / Decima & cluster scheduling & one allocator & resources; DAGs & no & rules; learned baselines \\
RLScheduler / DRAS & HPC batch queues & one allocator & resources; priorities & no & heuristics; traces \\
MPE / SMAC / GRF & navigation, control & multi-agents & movement or combat dynamics & cooperative or mixed & scripted agents; MARL \\
Melting Pot / MOSMAC & multi-objective tasks & multi-agents & domain-specific dynamics & yes & populations; MARL \\
\midrule
\sz & HPC job placement & multi-agents & 4-D capacity; masks; conflicts & cooperative or selfish & rules; protocol; CP-SAT; MARL; LLM \\
\bottomrule
\end{tabularx}
\end{table}

\paragraph{Coordination, learning, and planning.}
Each tick involves matching agents to jobs and destinations. Matching algorithms and communicating policies offer related approaches~\cite{kuhn1955hungarian,bayati2008maxproduct,loveland2025magnet}; shared four-dimensional capacities also require checking which assignments fit together.
Dec-POMDPs formalize decentralized control under uncertainty~\cite{bernstein2002complexity,oliehoek2016concise}, and centralized-training, decentralized-execution methods trade training signals for execution locality~\cite{dewitt2020ippo,yu2022mappo,rashid2020monotonic,sunehag2018vdn}.
LLM agents change the policy interface rather than the coordination problem~\cite{yao2023react,nagpal2025leveraging}, so \sz evaluates them through the same legal-action mask.
The CP-SAT constraint solver~\cite{perron2023cpsat} supplies plans for replay; its lower bounds apply to the optimization model.

\section{The SwarmZoo Environment Family}
\label{sec:swarmzoo}

\begin{figure}[tbp]
  \centering
  \includegraphics[width=\linewidth]{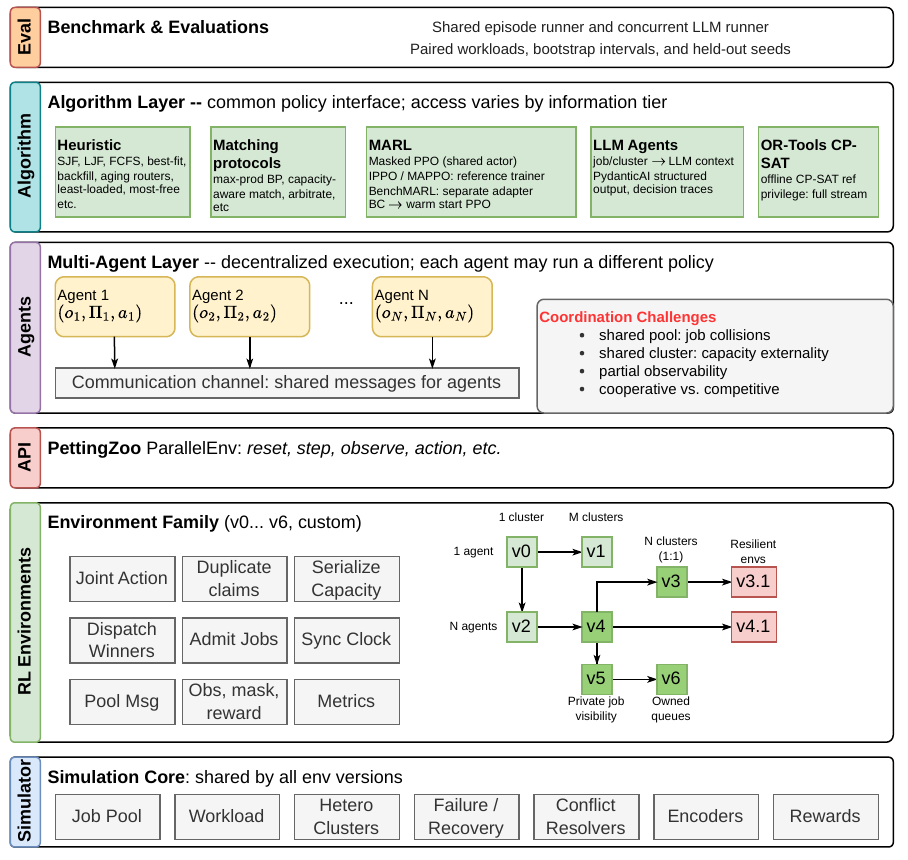}
  \caption{The six layers of \sz: benchmark evaluation, scheduling methods, multi-agent execution, the PettingZoo API, the environment family, and the shared simulation core. Environment nodes use the code identifiers in \cref{tab:environments}.}
  \label{fig:arch}
\end{figure}

\Cref{fig:arch} shows how the evaluation runner and policy families connect to the environments through the PettingZoo interface.

\subsection{Problem formulation}
\label{sec:formulation}

Every \sz environment is a finite-horizon, partially observable stochastic game in discrete time (one tick per step), played by $N$ agents $\{0,\dots,N-1\}$ over $M$ clusters.
A \emph{job} $j$ arrives at tick $\tau_j$ with an integer request $q_j\in\mathbb{Z}_{\ge 0}^{4}$ (cores, GPU cards, GB of memory, nodes) and runtime $w_j$.
A \emph{cluster} $c$ has capacity $\kappa_c$; its free capacity is $\kappa_c$ minus the requests of its running jobs, which are non-preemptive.
The simulator state holds the clock, the pending pool, each cluster's running set, the future arrival stream, and failure states where enabled; agents never observe it directly.

\paragraph{Observation.}
At each tick agent $i$ receives a flat \code{float32} vector $o_i^t\in[0,1]^{|o|}$ and a binary mask $m_i^t\in\{0,1\}^{KD_i+1}$.
Observations concatenate fixed-width blocks (\cref{tab:obsblocks}): $K$ pool slots, per-cluster telemetry, a private self summary, and optional peer, health, identity, message, or network blocks.
Each feature is divided by a fixed denominator and clipped, so the declared \code{Box} bounds hold.
What an agent sees depends on the environment: the full window on most environments, a private subset on \Partial, and its own stream on \Owners.

\begin{table}[tbp]
\centering
\small
\caption{Shared observation blocks. \Owners has a separate private-window layout.}
\label{tab:obsblocks}
\begin{tabular}{lrp{9.2cm}}
\toprule
Block & Width & Features \\
\midrule
Pool slot ($\times K$) & 7 & cpu, gpu, mem, nodes, walltime estimate, wait, valid \\
Cluster ($\times$ visible) & 9 & free cpu/gpu/mem/nodes, queue length, running, load, min/mean remaining runtime \\
Self (multi-agent) & 4 & own running, own incomplete, capacity share, completed fraction \\
Peer digest (\Bound) & 4 & peer mean/max/min load, peer mean free \\
Health (failure environments) & 2 per cluster & up, downtime remaining \\
\bottomrule
\end{tabular}
\end{table}

\paragraph{Action.}
Agent $i$ selects one discrete action
\begin{equation}
  a_i^t = s\cdot D_i + c \in \{0,\dots,KD_i\},
  \label{eq:action}
\end{equation}
for window slot $s<K$ and destination $c<D_i$.
$D_i=M$ when clusters are shared and $D_i=1$ when the agent has one destination (the single cluster of \Order and \Share, or the agent's own cluster on \Bound); the remaining index $a_i^t=KD_i$ is the no-op.
The mask allows a dispatch if the agent can see the job, access the cluster, and fit the request into its available capacity before anyone moves.
The mask uses the same codec as the action, so the two cannot disagree.
A pick that survives conflict resolution starts in the same tick, so an agent decides both run order and placement.

\paragraph{Reward.}
Let $U_t$ be the number of arrived but unfinished jobs and $n$ the number of jobs.
For the average turnaround time (\att) objective the global signal is $r^{g}_t=-U_t/n$. In the multi-agent environments, agent $i$ receives
\begin{equation}
  r_i^t=(1-\alpha)\,r^{\text{loc}}_{i,t}+\alpha\,r^{g}_t-\beta\,\mathbb{I}[a_i^t\ \text{illegal}],
  \label{eq:reward}
\end{equation}
where $r^{\text{loc}}_{i,t}$ is agent $i$'s throughput credit (completed walltime at $t$, divided by $n$) on \Share through \Partial and the owner's own turnaround accountant on \Owners.
$\beta=0.1$ is the illegal-action penalty, and $\mathbb{I}[a_i^t\ \text{illegal}]=1$ when the submitted action is masked out (an empty or stale slot, or a job that does not fit the chosen cluster); such an action runs as a no-op.
Losing a conflict is not illegal and draws no penalty; its cost appears as extra time the job spends in the system.
With legal actions, $\alpha=1$ gives all agents the team reward~\cite{bernstein2002complexity}; lower values also reward individual outcomes.
Total flow, makespan, and backlog time are selectable objectives, with a residual charge for unfinished work on truncation.

\paragraph{Metric and reward identity.}
\att is the mean of $f_j-\tau_j$ over completed jobs, where $f_j$ is the finish tick.
If all configured jobs complete, the global reward sums to $-\att$ on \Order.
On \Share through \Partial the reward is charged after the clock advances, so jobs already present at tick 0 miss one charged interval and $\sum_t r^g_t=-\att+n_0/n$, where $n_0$ is their number; for a fixed workload this offset is policy-independent.

\subsection{The shared simulation core}
\label{sec:core}

All environments import one module for job execution, conflict resolution, observation encoding, and reward accounting.
Every \code{step()} decodes the joint action, resolves conflicts, starts the winners, advances the clock, ticks the clusters (completions; failures where enabled), admits arrivals, pools messages, and encodes observations, masks, and rewards.
The window is FCFS-ordered, and jobs that fit no cluster's total capacity are rejected on arrival.

\begin{figure}[tbp]
\centering
\begin{minipage}[t]{0.44\linewidth}
  \centering
  \vspace{0pt}
  \includegraphics[width=\linewidth]{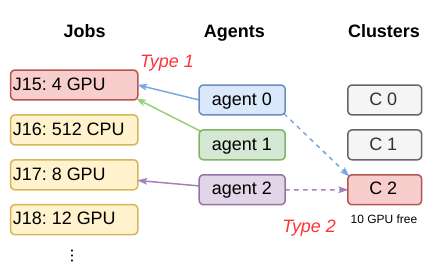}
  \captionof{figure}{Simultaneous choices in one \Contend tick. Agents 0 and 1 claim J15 (Type~1); J15 and J17 together request 12 GPUs from C2, which has 10 free (Type~2). Each action is legal on its own.}
  \label{fig:choices}
\end{minipage}\hfill
\begin{minipage}[t]{0.52\linewidth}
  \vspace{0pt}
  \captionof{algorithm}{Two-stage conflict resolution (default rules)}
  \label{alg:resolve}
  \footnotesize
  \begin{algorithmic}[1]
  \Require picks $\{i\mapsto(s_i,c_i)\}$, window $W$, generator $g$
  \For{each contested slot $s$ (sorted), contenders $C_s$}
    \State $w\gets C_s[\,g.\text{integers}(|C_s|)\,]$ \Comment{Type 1}
    \State keep $w$ with its cluster; others lose
  \EndFor
  \For{each cluster $c$ (sorted), survivors $S_c$}
    \State $\pi\gets g.\text{permutation}(S_c)$ \Comment{Type 2}
    \State $f\gets \text{free}(c)$
    \For{$i$ in $\pi$}
      \If{$q_{W[s_i]}\le f$}
        \State start $W[s_i]$ on $c$; $f\gets f-q_{W[s_i]}$
      \Else\ \State $i$ loses on capacity
      \EndIf
    \EndFor
  \EndFor
  \end{algorithmic}
\end{minipage}
\end{figure}

\paragraph{Conflict resolution.}
Agents act simultaneously and each mask is computed against the free capacity before anyone moves, so individually legal picks can conflict (\cref{fig:choices}).
The core resolves two types in a fixed order (\cref{alg:resolve}).
\emph{Type~1} (same job, global): if several agents pick the same slot, even with different target clusters, one winner keeps its cluster; only one physical job exists.
\emph{Type~2} (capacity, per cluster): the Type-1 survivors are grouped by target cluster and started in order while they fit; those that no longer fit lose the tick.
By default both orders are uniformly random, drawn from a dedicated stream with agents sorted first, so outcomes are order-independent and exactly reproducible.
The resolver is configurable: the Type-1 winner can follow random, fixed, or rotating agent priority, and the Type-2 order can be random, fixed, rotating, shortest estimated runtime first, smallest request first, or largest request first.
The deterministic rules model resource managers that serialize requests by priority, and they consume no random draw.

\paragraph{Named random streams.}
A single seed spawns independent generators through \code{SeedSequence.spawn}, one per concern: arrivals, sizes, conflict tie-breaks, scheduler tie-breaks, runtime-estimate noise, failures, partial observability, owner arrivals, network, and communication latency.
New streams are appended and spawning is prefix-stable, so adding a feature leaves the draws of existing ones unchanged.

\paragraph{Reduction tests.}
Tests check that a disabled extension recovers its base environment.
With matched workloads, full visibility and access, and identity and communication disabled, \Partial matches \Contend on observation and mask bytes, rewards, and episode endings in the test trajectories.
\BoundF and \ContendF with failures disabled reproduce the reward trajectories of \Bound and \Contend; their observations still carry the health block.
Every environment also has a determinism test: the same seed and actions give identical bytes.

\subsection{The environments}
\label{sec:environment-family}

\begin{table}[tbp]
\centering
\small
\caption{Environment names and code identifiers. $N$: agents; $M$: clusters; $|o|$, $|A|$: observation length and action count. T1: same job; T2: capacity.}
\label{tab:environments}
\setlength{\tabcolsep}{5pt}
\begin{tabular}{llcccccl}
\toprule
Name & id & $N$ & $M$ & $|o|$ & $|A|$ & Conflicts & Mechanism added \\
\midrule
\Order        & \vid{0}   & 1 & 1         & 121 & 17 & --    & job ordering \\
\Route        & \vid{1}   & 1 & 4         & 148 & 65 & --    & heterogeneous routing \\
\Share        & \vid{2}   & 3 & 1 shared  & 125 & 17 & T1+T2 & simultaneous dispatch \\
\Bound        & \vid{3}   & 3 & 3 (1:1)   & 129 & 17 & T1    & one owned cluster per agent \\
\Contend      & \vid{4}   & 4 & 4 shared  & 152 & 65 & T1+T2 & shared routing and contention \\
\BoundF       & \vid{3.1} & 3 & 3 (1:1)   & 132 & 17 & T1    & \Bound with cluster failures \\
\ContendF     & \vid{4.1} & 4 & 4 shared  & 160 & 65 & T1+T2 & \Contend with cluster failures \\
\Partial      & \vid{5}   & 4 & 4 shared  & 166 & 65 & T1+T2 & partial visibility, accounts, messages \\
\Owners       & \vid{6}   & 4 & 4 shared  & 124 & 33 & T2    & owned arrival streams, selfish reward \\
\bottomrule
\end{tabular}
\end{table}

\Cref{tab:environments} uses $K=16$ ($K=8$ on \Owners). The code identifiers describe related mechanisms rather than an order of difficulty.
\Order isolates run ordering on one cluster.
\Route adds four heterogeneous clusters (HET4: balanced, CPU-heavy, GPU-heavy, and large-memory).
\Share adds three simultaneous dispatchers on one large cluster.
\Bound gives each of three agents its own cluster but a shared queue, so only same-job conflicts remain.
\Contend combines four agents, four shared heterogeneous clusters, and both conflict types.

\paragraph{Failures (\BoundF, \ContendF).}
Clusters fail independently ($p_f{=}0.01$ per tick) with exponential repair (mean 15 ticks).
Running jobs are cancelled and requeued with their original arrival times, so lost work remains visible in turnaround; masks hide offline clusters, and a health block is appended to observations.

\paragraph{Partial visibility and communication (\Partial).}
When agents share both queue and clusters, they can often align without messages.
\Partial breaks that symmetry with a private visibility matrix (full, uniform, or correlated) and per-cluster access rights (full, uniform, round-robin, or correlated). A reachability check ensures that a job that can be served has a viewer with access to a suitable cluster.
An optional blackboard channel pools one short message per agent (mean, sum, max, attention, or a hand-written summary), and an optional consensus mode splits each tick into \textsc{announce} and \textsc{commit} phases over a complete, ring-with-shortcuts, or Erd\H{o}s--R\'enyi topology, with jitter and dropout.
The canonical configuration disables the channel to isolate partial visibility.

\paragraph{Self-interested owners (\Owners).}
Each agent owns an arrival stream: owner $i$ receives $\lfloor n/N\rfloor$ jobs (one more if $i<n \bmod N$) at rate $\lambda/N$ from a prefix-stable substream, with a GPU-heavy, CPU-heavy, or bursty archetype assigned round-robin.
The mask is ``own job \emph{and} fits'', so Type-1 conflicts cannot occur and competition moves to shared capacity.
The local reward is the owner's own turnaround ($\alpha{=}0$), which lets us audit coordination conventions against unilateral deviation.
A network seam exposes each owner's adjacency row.

\paragraph{Custom compositions.}
A \code{custom\_env} builder composes shared or private queues, bound or routed clusters, full or partial observation, and failures at user-chosen $N$, $M$, workload, capacity scale, objective, and reward blend.
PettingZoo methods run on these compositions unchanged; a specialized protocol or CP-SAT model must be checked against the chosen semantics.

\section{SwarmZoo-Bench: Evaluation Protocol}
\label{sec:protocol}

At each tick a method submits one action per agent.
Comparisons pair methods on workload seeds; tie-breaks use a separate seeded stream and depend on the conflicts that arise.

\subsection{Canonical workloads}

\begin{table}[tbp]
\centering
\small
\caption{Canonical configurations. Capacities are (cores, cards, GB, nodes).}
\label{tab:configs}
\begin{tabular}{lrrrrl}
\toprule
Env & $N$ & $M$ & Jobs & $\lambda$ & Clusters and notes \\
\midrule
\Order    & 1 & 1 & 60  & 0.7 & BALANCED $(256,16,2048,32)$ \\
\Route    & 1 & 4 & 80  & 1.0 & HET4 \\
\Share    & 3 & 1 & 80  & 1.2 & one shared cluster $(512,32,4096,64)$ \\
\Bound    & 3 & 3 & 90  & 1.3 & BALANCED per agent; aggregate peer digest \\
\Contend  & 4 & 4 & 100 & 1.5 & HET4 \\
\BoundF   & 3 & 3 & 90  & 1.3 & \Bound with $p_f{=}0.01$, mean repair 15 \\
\ContendF & 4 & 4 & 100 & 1.5 & \Contend with $p_f{=}0.01$, mean repair 15 \\
\Partial  & 4 & 4 & 100 & 6.0 & HET4; uniform visibility 0.5; full accounts; no channel \\
\Owners   & 4 & 4 & 100 & 6.0 & HET4; GPU-heavy, CPU-heavy, bursty owners; $\alpha{=}0$; $K{=}8$ \\
\bottomrule
\end{tabular}
\end{table}

Except for the owner-specific streams, arrivals are Poisson at rate $\lambda$, requests are drawn independently per axis from fixed menus (cores $\{8,\dots,128\}$, cards $\{0,1,2,4,8\}$, GB $\{16,\dots,1024\}$, nodes $\{1,2,4,8\}$), and walltimes are uniform on $[2,15]$ ticks (\cref{tab:configs}).
HET4 consists of BALANCED $(256,16,2048,32)$, CPU-HEAVY $(1024,4,2048,32)$, GPU-HEAVY $(256,32,1024,16)$, and LARGE-MEM $(256,16,4096,32)$.
The window holds $K{=}16$ jobs ($K{=}8$ on \Owners); $\alpha{=}0.5$ and $\beta{=}0.1$ on \Share through \Partial.
\Contend runs at $\lambda{=}1.5$ while \Partial and \Owners run a congested $\lambda{=}6$, and \Partial also hides half of the queue from each agent; a matched factorial (\cref{sec:loadvis}) separates the two factors.
Runtime estimates equal runtimes unless stated, and episodes are truncated at 2000 ticks.

\subsection{Information tiers and methods}

Each method is labeled by the information it uses at execution.
\emph{obs}: local observation and mask, including public cluster telemetry. Staggered rules also use the dispatcher's fixed seat.
\emph{protocol}: obs, plus messages that the agents exchange within the tick.
\emph{privileged}: simulator internals; the offline planner also sees future arrivals.
Privileged methods are references, not competitors.

\paragraph{Random choice (obs).}
\meth{random} picks uniformly among the legal actions other than the no-op.
It is a strong multi-agent control: random picks still collide (141 lost dispatches per episode on \Contend), but not on the same job tick after tick the way identical rules do.
\meth{random+wait} samples from all legal actions including the no-op and is the action-support-matched control for learned categorical policies.

\paragraph{Rules (obs).}
\meth{fcfs} picks the oldest legal job (the lowest legal slot of the FCFS window), \meth{sjf} the shortest estimated walltime; both break ties toward the least-loaded fitting cluster (using \code{float64} cluster load, reconstructible from public free-resource counts and capacities, rather than \code{float32} observation rounding).
With several agents, a rule runs in one of three modes.
In \meth{@same} every agent takes its top choice.
In \meth{@pair} agent $i$ takes rank $i$ of the legal (job, cluster) actions; because one job occupies several consecutive ranks, agents can still claim the same job through different clusters.
In \meth{@job} the ranking is deduplicated by job (each job keeps its best destination) and agent $i$ takes the $i$-th distinct job.
Both staggered modes fall back to rank 0 when fewer candidates exist and coincide when $D_i{=}1$.
On \Owners, staggering applies to each owner's private window, so it can decorrelate cluster choices but not job claims.
The extended rule libraries have 23 policies for \Order and 17 for \Route (\cref{sec:single}).

\paragraph{Coordination protocol (protocol).}
Each tick runs one coordination phase.
Every agent that still needs a job names its favorite (job, cluster) pair; all agents apply the same public rule to these proposals (best SJF score wins, ties go to the lower agent index, and a pick stands only if the job is still unclaimed and still fits), and losers name their next choice.
The routed matcher stops when no proposal changes the assignment, within $NM+K+2$ iterations. Across 20 canonical seeds, \Contend and \Partial average 2.62 and 3.26 iterations per tick (maxima 16 and 17), and 4.95 and 4.86 proposals, respectively. The simulation assumes reliable within-phase broadcasts; timings exclude network transport.
Each proposal carries the slot, target cluster, scalar utility, and 4-D request.
There is no coordinator: everyone sees the same proposals and applies the same rule.
On \Contend, \ContendF, and \Partial the utility is SJF with a small tie-break toward clusters with more free capacity; on \Share, \Bound, and \BoundF the same convention keeps a free-capacity tally per cluster; on \Owners the rule is restricted to each owner's jobs.
Under full visibility with deterministic scores the proposals mostly repeat what everyone already sees, but under partial visibility, or with random scores, a proposal carries information the others lack; proposals are messages sent by the method, not a second observation channel.
\meth{protocol@random} keeps arbitration and capacity accounting but gives independent random scores to legal job--cluster pairs. On multiple clusters this changes destination preferences as well as job order.

\paragraph{CP-SAT references (privileged).}
The offline model (\meth{CP-SAT off.}) plans from the full job stream at cluster level.
Each job has an interval with start $s_j\ge\tau_j$ and duration $w_j$, optionally assigned to a cluster; \code{AddCumulative} enforces each resource axis on every cluster; at most $N$ jobs start per tick (one on \Order and \Route); and the objective is total flow $\sum_j(s_j+w_j-\tau_j)$ or makespan.
The solver uses 8 workers and a 3\,s limit (5\,s on \Partial, whose warm-start hint is generated from isolated copies of the jobs).
The model plans job-to-cluster rather than job-to-agent assignments and ignores the window order, per-agent accounts, and visibility; the plan is replayed tick by tick, and all reported costs are replayed costs.
The receding-horizon variant (\meth{CP-SAT RH}) re-solves every tick over the running and visible jobs with a 0.02--0.05\,s wall-clock limit.
On \Order through \Share it schedules these jobs over a horizon; on \Bound, \Contend, and \Partial it reduces to a per-tick weighted assignment (SJF weight plus age) of visible jobs to agents and free capacity; resilient variants on the failure environments react to outages.
Because the limit is wall-clock time, RH results are sensitive to CPU contention, and we report none from runs on a loaded node.
For this minimization problem a returned plan is an \emph{upper bound} on the optimum of the model, not on every simulator constraint.
We call it a reference, not an optimum, unless CP-SAT proves optimality (\cref{sec:solver}).
Let $U$ be the model incumbent, $L$ its lower bound, and $R$ the cost of replay in the simulator. For policy cost $C$ the measured gap is $C-R$; $U-L$ concerns only the model solve. The separate certificate archive for \Order through \Contend records one-worker solves and cannot certify the eight-worker replay results.

\paragraph{MARL (obs).}
We train a shared actor~\cite{gupta2017cooperative} with proximal policy optimization (PPO)~\cite{schulman2017ppo} and generalized advantage estimation (GAE)~\cite{schulman2016gae}. IPPO's critic sees one agent's observation~\cite{dewitt2020ippo}; MAPPO's sees all agents' observations in a fixed order during training~\cite{yu2022mappo}.
Illegal logits are set to $-\infty$ inside the distribution~\cite{huang2022masking}, so sampling, log-probabilities, and evaluation share one mask.
Actor and critic are two-layer tanh MLPs of width 128, trained with Adam (learning rate $10^{-3}$), $\gamma{=}0.95$, $\lambda_{\text{GAE}}{=}0.95$, clip 0.2, entropy coefficient 0.005, value coefficient 0.5, 4 epochs, and minibatches of 256; GAE is computed per (episode, agent) segment.
Each environment's own reward is used ($\alpha{=}0.5$; $\alpha{=}0$ on \Owners).
We train for 100 updates (target 4,096 agent steps each; 4,098 on three-agent environments) with three training seeds, with reset seeds generated deterministically from the training seed, and evaluate on held-out seeds 100--119 by sampling and greedily; evaluation separates natural termination from truncation.
A BenchMARL adapter~\cite{bettini2024benchmarl} exposes MAPPO, IPPO, MASAC, ISAC, QMIX~\cite{rashid2020monotonic}, VDN~\cite{sunehag2018vdn}, and IQL through the same masked observation; we used it to verify execution, not for the comparison.

\paragraph{Zero-shot LLM agents (obs).}
Each agent renders $(o_i,m_i)$ as a prompt in physical units: an introspection layer reads $K$, $M$, the observation layout, and capacities from the environment, and converts normalized features back to cores, cards, GB, nodes, and ticks.
The system prompt states that agents act simultaneously and that the facility resolves conflicts, and the prompt lists the legal candidates.
An agent queries the model only if it has at least two legal dispatches, excluding the no-op. Agents query concurrently.
The answer is validated against a schema (\code{PickJob} when $D_i{=}1$, \code{PickJobCluster} otherwise) and the mask, and the agent falls back to a deterministic greedy pick on any validation error, timeout, or illegal choice; the fallback is part of the measured policy.
Every decision is logged with prompt hash, decision, latency, tokens, gating status, and fallback cause.
For the repeated runs, models were served locally with vLLM~\cite{kwon2023vllm}, one model per NVIDIA A100-80GB, with a 2,048-token output cap, a 90\,s timeout, and temperature 0; GPT-OSS samples at its default, because the agent library drops the temperature for reasoning models.

\subsection{Metrics and statistics}

Besides \att we report makespan, the 95th-percentile turnaround (p95), bounded slowdown (BSLD) on traces, conflicts lost by type, and decision time per tick for the whole joint policy.
Spread metrics use Jain's index~\cite{jain1984fairness}: turnaround equality on \Order, completion equality across agents, and load balance across clusters; they measure evenness, not fairness in the allocation sense.
Three counters are easy to confuse.
An \emph{illegal action} is a submitted action that the mask forbade; losing a conflict is not illegal.
A \emph{rejected job} fits no cluster's total capacity and is discarded on arrival.
A \emph{truncated} episode hits the 2000-tick cap and is marked as not comparable.
All three counts are zero in the canonical non-learned comparison.
We report paired bootstrap 95\% confidence intervals ($10^4$ resamples) of per-seed differences.

For MARL we first average the three trained policies on each held-out workload, so the intervals are over 20 workloads rather than 60 correlated rows.

\subsection{Coverage and compute}

\begin{table}[tbp]
\centering
\small
\caption{Coverage by family: workload seeds per environment. $3{\times}20$: three policies on the same 20 held-out seeds. $^\dagger$Extended rules: 50 seeds; \Order cloning/PPO: 50, beam search: 10. $^\ddagger$Repeated 15- and 100-job runs; other LLM entries are single 15-job episodes.}
\label{tab:coverage}
\resizebox{\linewidth}{!}{%
\begin{tabular}{lccccc}
\toprule
Env & Rules, protocol & CP-SAT offline & CP-SAT RH & IPPO, MAPPO & LLM agents \\
\midrule
\Order, \Route & 20$^\dagger$ & 20 & 20 & -- & 1 \\
\Share, \Bound & 20 & 20 & 20 & $3{\times}20$ & 1 \\
\Contend & 20 & 20 & 20 & $3{\times}20$ & 10$^\ddagger$ \\
\BoundF, \ContendF & 20 & -- & 20 & $3{\times}20$ & -- \\
\Partial & 20 & 20 & 20 & $3{\times}20$ & 1 \\
\Owners & 20 & -- & -- & $3{\times}20$ & 1 \\
\midrule
\multicolumn{6}{p{0.92\linewidth}}{\footnotesize Stress tests: 20 paired seeds, except joint scaling (5). Traces: 20 segments per site. The wider \Share rule comparison and separate Contend-60 reward control use 10 seeds each.} \\
\bottomrule
\end{tabular}}
\end{table}

\Cref{tab:coverage} lists, in one place, which method families run where and on how many paired seeds.
The simulator, rules, protocol, and CP-SAT run on AMD EPYC CPUs, and MARL is trained on CPUs.
The repeated LLM runs used local GPUs. The exploratory snapshot used remote endpoints, including a hosted Ollama service.

\section{Results}
\label{sec:results}

We first separate the sources of the canonical gaps (\cref{sec:cross,sec:ablate,sec:resolver}), then vary load, visibility, runtime estimates, and agent failures (\cref{sec:loadvis,sec:stress}) and replay real traces (\cref{sec:traces}).
We then examine the CP-SAT references (\cref{sec:solver}), the single-agent controls (\cref{sec:single}), MARL (\cref{sec:learning}), LLM agents (\cref{sec:llm}), self-interested owners (\cref{sec:owners}), and scale (\cref{sec:scale}).

\begin{table}[tbp]
\centering
\caption{Canonical mean \att in ticks (20 paired workloads). Brackets: mean dispatches lost to either conflict type, rounded to whole counts. Bold: lowest non-privileged mean shown; n/a: inapplicable or unavailable.}
\label{tab:cross}
\footnotesize
\setlength{\tabcolsep}{3.6pt}
\begin{tabular}{l rrrrr r rr}
\toprule
& \multicolumn{5}{c}{obs} & protocol & \multicolumn{2}{c}{privileged} \\
\cmidrule(lr){2-6}\cmidrule(lr){7-7}\cmidrule(lr){8-9}
Env & \meth{random} & \meth{fcfs@same} & \meth{sjf@same} & \meth{sjf@pair} & \meth{sjf@job} & \meth{protocol} & \meth{CP-SAT RH} & \meth{CP-SAT off.} \\
\midrule
\Order    & 22.99 & 22.98 & \textbf{20.08} & n/a & n/a & n/a & 19.54 & 18.98 \\
\Route    & 12.33 & 12.39 & \textbf{12.32} & n/a & n/a & n/a & 12.29 & 12.31 \\
\Share    & 13.09 [90] & 18.11 [160] & 17.34 [160] & 11.97 [78] & 11.97 [78] & \textbf{11.60} [0] & 11.62 & 11.50 \\
\Bound    & 10.47 [42] & 11.41 [54] & 11.77 [67] & 10.14 [37] & 10.14 [37] & \textbf{9.90} [0] & 9.79 & 9.68 \\
\Contend  & 9.73 [141] & 24.55 [300] & 24.49 [300] & 10.21 [149] & 9.69 [135] & \textbf{9.28} [0] & 9.09 & 8.90 \\
\BoundF   & 14.22 [30] & 15.86 [43] & 15.14 [53] & 13.32 [27] & 13.32 [27] & \textbf{12.82} [0] & 12.84 & n/a \\
\ContendF & 12.44 [154] & 28.83 [324] & 27.79 [325] & 12.68 [153] & 11.84 [139] & \textbf{11.17} [0] & 11.08 & n/a \\
\Partial  & 21.48 [73] & 24.64 [102] & 23.39 [92] & 21.08 [71] & 22.12 [84] & \textbf{17.10} [0] & 16.55 & 20.94 \\
\Owners   & 16.58 [26] & 18.06 [39] & 16.73 [32] & 16.07 [24] & 17.65 [35] & \textbf{14.28} [0] & n/a & n/a \\
\bottomrule
\end{tabular}
\end{table}

\begin{figure}[tbp]
  \centering
  \includegraphics[width=0.96\linewidth]{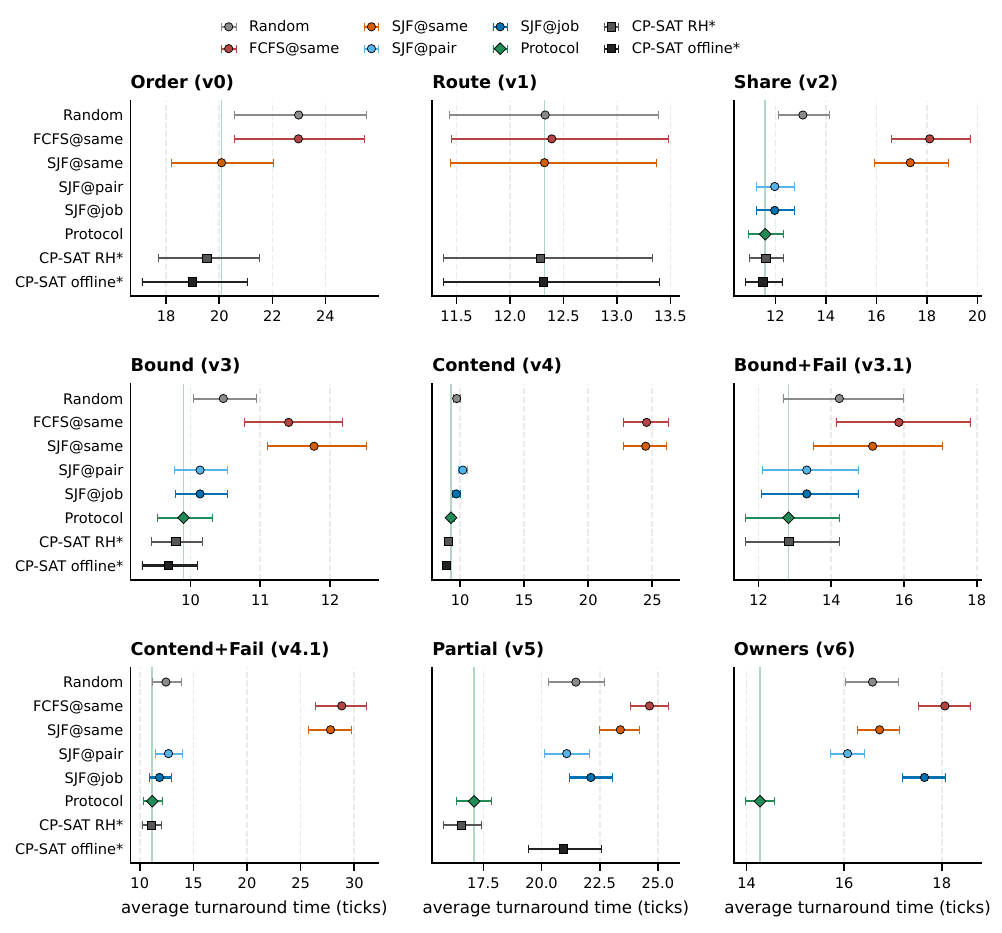}
  \caption{\att by method and environment: means over 20 paired seeds with 95\% bootstrap intervals. Green lines mark the lowest non-privileged mean; asterisks mark privileged references. \Cref{tab:version-results} gives the numbers with p95 and makespan.}
  \label{fig:version-summary}
\end{figure}

\subsection{The canonical comparison}
\label{sec:cross}

The detailed canonical comparison (\cref{tab:version-results}) contains 1,380 method--workload episodes, all completed without truncation or rejection. \Cref{tab:cross,fig:version-summary} summarize the main comparisons.

\clearpage
\begingroup
\footnotesize
\renewcommand{\arraystretch}{0.98}
\begin{longtable}{llrrrr}
\caption{Canonical results: means over 20 seeds and 95\% bootstrap intervals for \att. Conflicts are losses per episode. Bold: lowest non-privileged mean \att; asterisk: privileged reference.}\label{tab:version-results}\\
\toprule
Env & Method & \att{} [95\% CI] & p95 & Makespan & Conflicts \\
\midrule
\endfirsthead
\multicolumn{6}{c}{\tablename\ \thetable\ (continued)}\\
\toprule
Env & Method & \att{} [95\% CI] & p95 & Makespan & Conflicts \\
\midrule
\endhead
\midrule\multicolumn{6}{r}{Continued on next page}\\
\endfoot
\bottomrule\endlastfoot
\Order & \meth{random} & 22.99 [20.49,25.54] & 66.3 & 140.3 & -- \\
 & \meth{fcfs@same} & 22.98 [20.47,25.42] & 52.2 & 138.8 & -- \\
 & \meth{sjf@same} & \textbf{20.08 [18.19,22.04]} & 64.6 & 143.5 & -- \\
 & \meth{CP-SAT RH}* & 19.54 [17.67,21.46] & 60.1 & 140.6 & -- \\
 & \meth{CP-SAT offline}* & 18.98 [17.09,21.04] & 62.5 & 139.8 & -- \\
\addlinespace[3pt]
\Route & \meth{random} & 12.33 [11.42,13.39] & 24.2 & 100.1 & -- \\
 & \meth{fcfs@same} & 12.39 [11.46,13.49] & 20.2 & 100.5 & -- \\
 & \meth{sjf@same} & \textbf{12.32 [11.41,13.39]} & 33.1 & 103.0 & -- \\
 & \meth{CP-SAT RH}* & 12.29 [11.39,13.36] & 28.5 & 102.1 & -- \\
 & \meth{CP-SAT offline}* & 12.31 [11.41,13.39] & 32.9 & 102.2 & -- \\
\addlinespace[3pt]
\Share & \meth{random} & 13.09 [12.14,14.13] & 27.4 & 92.5 & 89.7 \\
 & \meth{fcfs@same} & 18.11 [16.60,19.67] & 30.5 & 100.7 & 160.0 \\
 & \meth{sjf@same} & 17.34 [15.93,18.80] & 53.4 & 106.3 & 160.0 \\
 & \meth{fcfs@pair} & 12.99 [11.94,14.18] & 24.5 & 91.8 & 83.0 \\
 & \meth{sjf@pair} & 11.97 [11.26,12.77] & 27.3 & 93.2 & 77.8 \\
 & \meth{sjf@job} & 11.97 [11.26,12.75] & 27.3 & 93.2 & 77.8 \\
 & \meth{protocol} & \textbf{11.60 [10.95,12.32]} & 26.5 & 93.0 & 0.0 \\
 & \meth{CP-SAT RH}* & 11.62 [10.96,12.34] & 26.2 & 92.0 & 0.0 \\
 & \meth{CP-SAT offline}* & 11.50 [10.84,12.25] & 26.8 & 91.5 & 0.0 \\
\addlinespace[3pt]
\Bound & \meth{random} & 10.47 [10.05,10.95] & 19.3 & 87.2 & 41.6 \\
 & \meth{fcfs@same} & 11.41 [10.78,12.18] & 19.4 & 87.8 & 54.1 \\
 & \meth{sjf@same} & 11.77 [11.12,12.54] & 27.0 & 92.7 & 67.2 \\
 & \meth{fcfs@pair} & 10.31 [9.87,10.80] & 18.3 & 86.0 & 35.0 \\
 & \meth{sjf@pair} & 10.14 [9.79,10.53] & 19.3 & 88.8 & 36.9 \\
 & \meth{sjf@job} & 10.14 [9.78,10.53] & 19.3 & 88.8 & 36.9 \\
 & \meth{protocol} & \textbf{9.90 [9.53,10.29]} & 18.7 & 87.9 & 0.0 \\
 & \meth{CP-SAT RH}* & 9.79 [9.45,10.18] & 18.0 & 87.1 & 0.0 \\
 & \meth{CP-SAT offline}* & 9.68 [9.32,10.10] & 16.3 & 86.1 & 0.0 \\
\addlinespace[3pt]
\Contend & \meth{random} & 9.73 [9.45,10.03] & 16.8 & 82.8 & 141.4 \\
 & \meth{fcfs@same} & 24.55 [22.80,26.27] & 41.0 & 112.0 & 300.0 \\
 & \meth{sjf@same} & 24.49 [22.76,26.16] & 76.5 & 116.5 & 300.0 \\
 & \meth{fcfs@pair} & 10.32 [10.03,10.60] & 17.1 & 83.0 & 151.4 \\
 & \meth{sjf@pair} & 10.21 [9.87,10.58] & 19.7 & 84.6 & 149.4 \\
 & \meth{sjf@job} & 9.69 [9.41,9.99] & 17.0 & 83.0 & 134.6 \\
 & \meth{protocol} & \textbf{9.28 [9.05,9.52]} & 16.2 & 82.6 & 0.0 \\
 & \meth{CP-SAT RH}* & 9.09 [8.92,9.28] & 15.5 & 82.0 & 0.0 \\
 & \meth{CP-SAT offline}* & 8.90 [8.70,9.14] & 15.0 & 81.5 & 0.0 \\
\addlinespace[3pt]
\pagebreak[4]
\BoundF & \meth{random} & 14.22 [12.68,15.96] & 32.5 & 100.9 & 30.2 \\
 & \meth{fcfs@same} & 15.86 [14.12,17.85] & 31.0 & 100.7 & 42.5 \\
 & \meth{sjf@same} & 15.14 [13.48,17.02] & 39.4 & 106.6 & 52.8 \\
 & \meth{fcfs@pair} & 14.56 [12.73,16.71] & 30.9 & 100.3 & 26.4 \\
 & \meth{sjf@pair} & 13.32 [12.09,14.72] & 33.1 & 101.1 & 26.9 \\
 & \meth{sjf@job} & 13.32 [12.03,14.73] & 33.1 & 101.1 & 26.9 \\
 & \meth{protocol} & \textbf{12.82 [11.63,14.18]} & 33.0 & 101.5 & 0.0 \\
 & \meth{CP-SAT RH}* & 12.84 [11.63,14.24] & 33.2 & 101.2 & 0.0 \\
\addlinespace[3pt]
\ContendF & \meth{random} & 12.44 [11.17,13.90] & 26.8 & 91.9 & 154.1 \\
 & \meth{fcfs@same} & 28.83 [26.40,31.18] & 49.2 & 122.4 & 324.0 \\
 & \meth{sjf@same} & 27.79 [25.66,29.71] & 84.6 & 130.2 & 324.6 \\
 & \meth{fcfs@pair} & 13.55 [11.94,15.46] & 26.0 & 93.3 & 157.4 \\
 & \meth{sjf@pair} & 12.68 [11.52,13.93] & 29.6 & 94.5 & 153.1 \\
 & \meth{sjf@job} & 11.84 [10.91,12.88] & 26.3 & 93.1 & 139.0 \\
 & \meth{protocol} & \textbf{11.17 [10.33,12.03]} & 25.4 & 91.8 & 0.0 \\
 & \meth{CP-SAT RH}* & 11.08 [10.21,12.06] & 24.9 & 93.0 & 0.0 \\
\addlinespace[3pt]
\Partial & \meth{random} & 21.48 [20.31,22.67] & 42.1 & 63.9 & 72.6 \\
 & \meth{fcfs@same} & 24.64 [23.84,25.49] & 43.4 & 65.8 & 101.6 \\
 & \meth{sjf@same} & 23.39 [22.48,24.24] & 50.1 & 68.5 & 92.4 \\
 & \meth{fcfs@pair} & 22.11 [21.15,23.06] & 40.9 & 63.2 & 79.2 \\
 & \meth{sjf@pair} & 21.08 [20.10,22.06] & 43.4 & 64.5 & 71.5 \\
 & \meth{sjf@job} & 22.12 [21.18,23.05] & 44.8 & 65.8 & 84.2 \\
 & \meth{protocol} & \textbf{17.10 [16.36,17.87]} & 40.1 & 60.5 & 0.0 \\
 & \meth{CP-SAT RH}* & 16.55 [15.79,17.40] & 38.1 & 59.0 & 0.0 \\
 & \meth{CP-SAT offline}* & 20.94 [19.44,22.61] & 46.9 & 68.2 & 0.0 \\
\addlinespace[3pt]
\Owners & \meth{random} & 16.58 [16.02,17.11] & 33.6 & 50.7 & 25.6 \\
 & \meth{fcfs@same} & 18.06 [17.52,18.57] & 33.4 & 53.0 & 38.5 \\
 & \meth{sjf@same} & 16.73 [16.29,17.14] & 39.9 & 55.5 & 31.8 \\
 & \meth{fcfs@pair} & 16.70 [16.30,17.09] & 31.9 & 51.1 & 26.8 \\
 & \meth{sjf@pair} & 16.07 [15.72,16.43] & 37.2 & 53.0 & 23.9 \\
 & \meth{sjf@job} & 17.65 [17.19,18.07] & 38.0 & 54.0 & 35.3 \\
 & \meth{protocol} & \textbf{14.28 [13.98,14.56]} & 34.3 & 50.4 & 0.0 \\
\addlinespace[3pt]
\end{longtable}
\endgroup

\paragraph{Turnaround separates policies only in some regimes.}
On \Order, job selection matters: SJF improves on FCFS by 13\% and is 5.8\% above the offline reference, but it has a larger p95 (64.6 vs 52.2) and makespan (143.5 vs 138.8).
On \Route all methods lie within 1\% even though their p95 ranges from 20.2 to 33.1; sustained backlog with one dispatch per tick fixes the multiset of dispatch ticks and with it \att (\cref{sec:single}).

\paragraph{Identical job choices waste dispatches.}
On \Share and \Contend, identical deterministic copies lose $N{-}1$ dispatches per job: 160 and 300 losses per episode, respectively. On \Contend their mean turnaround is 2.5 times that of random choice.
Beating identical copies is therefore a weak baseline.
Decorrelating the agents recovers most of the loss, and how they are decorrelated matters.
On \Contend and \ContendF, \meth{sjf@job} beats \meth{sjf@pair} (9.69 vs 10.21 and 11.84 vs 12.68), because pair staggering still lets agents claim the same job through different clusters.
On \Partial and \Owners, where visibility or ownership already separates the agents, \meth{sjf@pair} is better (21.08 vs 22.12 and 16.07 vs 17.65).
Explicit arbitration removes all conflicts.

\paragraph{Coordination on the canonical workloads.}
The protocol has the lowest non-privileged mean in each multi-agent environment in the canonical comparison.
It trails the offline reference by 0.10--0.38 ticks on \Share through \Contend (4.3\% on \Contend), and it is tied with or ahead of the time-limited RH incumbent on \Share and \BoundF, which a feasible reference does not forbid.

\paragraph{A plan must be executable.}
On \Partial the offline plan ignores who sees each job. Its replay and random choice have similar mean \att (20.94 vs 21.48; paired difference $-0.54$ $[-1.47,0.63]$). The visibility-aware RH planner reaches 16.55.
On \Owners, Jain's completion index is 1.0 for every method because each owner eventually completes the same number of jobs, so completion equality says nothing about waiting time there.

\subsection{Arbitration, priority, and decorrelation}
\label{sec:ablate}

\begin{table}[tbp]
\centering
\small
\caption{Two controls (20 paired seeds). $\Delta$ is \meth{random+wait} $-$ \meth{random}, or \meth{protocol@random} $-$ \meth{protocol}; positive is worse.}
\label{tab:coord-ablation}
\begin{tabular}{l rrr rrr}
\toprule
& \multicolumn{3}{c}{\meth{random+wait}} & \multicolumn{3}{c}{\meth{protocol@random}} \\
\cmidrule(lr){2-4}\cmidrule(lr){5-7}
Env & \att & $\Delta$ [95\% CI] & conflicts & \att & $\Delta$ [95\% CI] & conflicts \\
\midrule
\Share    & 13.35 & $+0.26$ $[-0.00,0.51]$ & 49.8 & 12.34 & $+0.74$ $[0.46,1.04]$ & 0 \\
\Bound    & 11.58 & $+1.11$ $[0.87,1.41]$ & 16.7 & 10.25 & $+0.35$ $[0.13,0.65]$ & 0 \\
\Contend  & 10.03 & $+0.30$ $[0.13,0.51]$ & 94.0 & 9.35 & $+0.07$ $[-0.09,0.22]$ & 0 \\
\BoundF   & 16.14 & $+1.92$ $[1.48,2.40]$ & 13.2 & 14.15 & $+1.33$ $[0.75,2.01]$ & 0 \\
\ContendF & 12.92 & $+0.47$ $[0.04,0.98]$ & 101.2 & 11.72 & $+0.55$ $[0.15,1.01]$ & 0 \\
\Partial  & 22.06 & $+0.58$ $[-0.04,1.21]$ & 50.9 & 19.34 & $+2.23$ $[1.67,2.84]$ & 0 \\
\bottomrule
\end{tabular}
\end{table}

\Cref{tab:coord-ablation} separates arbitration from priority.
On \Contend, randomizing pair preferences within the protocol keeps conflicts at zero and changes \att by only $+0.07$ ticks ($[-0.09,0.22]$). Arbitration retains most of the gain over independent random choice.
The same change costs 0.74 ticks on \Share, 1.33 on \BoundF, and 2.23 on \Partial. On \Share each job has just one destination, so the comparison isolates job priority.
Adding the no-op to random choice reduces conflicts because agents sometimes withdraw, but usually increases turnaround.

\begin{table}[tbp]
\centering
\small
\caption{\Share with a wider rule library, \meth{same} vs staggered mode (10 seeds). On \Share, \meth{@pair} and \meth{@job} coincide.}
\label{tab:v2}
\begin{tabular}{lrrrr}
\toprule
& \multicolumn{2}{c}{\meth{same}} & \multicolumn{2}{c}{staggered} \\
\cmidrule(lr){2-3}\cmidrule(lr){4-5}
Rule & \att & conflicts & \att & conflicts \\
\midrule
fcfs (strict) & 26.27 & 160.0 & 26.27 & 160.0 \\
fcfs with skip (greedy) & 19.54 & 160.0 & 14.07 & 82.6 \\
sjf           & 18.89 & 160.0 & \textbf{12.74} & 75.4 \\
longest first & 22.54 & 160.0 & 14.35 & 80.5 \\
random        & \textbf{13.95} & 89.8 & 14.15 & 92.2 \\
\bottomrule
\end{tabular}
\end{table}

\Cref{tab:v2} isolates the coordination mode on \Share with a wider rule library.
Under \meth{same}, every deterministic rule logs exactly $160=2\times80$ conflicts: two of three agents lose every dispatch, and random choice ``wins'' only because it is the one rule that decorrelates the agents.
Staggering halves the conflicts; staggered SJF then beats random, while greedy and longest-first come close but do not, and the single-agent ordering reappears (SJF best on \att, longest-first best on makespan).
Strict FCFS offers one candidate per tick, so it cannot be staggered.
A learner should therefore be compared against decorrelated or coordinated rules, since beating \meth{same} requires only decorrelation.

\subsection{Conflict-resolution rules}
\label{sec:resolver}

\begin{table}[tbp]
\centering
\small
\caption{\att under six conflict rules (Type-1 / Type-2), 20 paired seeds.}
\label{tab:resolver}
\setlength{\tabcolsep}{4pt}
\begin{tabular}{llrrrrrr}
\toprule
Env & T1 / T2 & \meth{random} & \meth{sjf@same} & \meth{sjf@pair} & \meth{sjf@job} & \meth{fcfs@job} & \meth{protocol} \\
\midrule
\Contend & random / random (default) & 9.73 & 24.49 & 10.21 & 9.69 & 9.62 & 9.28 \\
 & fixed / fixed & 9.74 & 24.49 & 10.28 & 9.39 & 9.61 & 9.28 \\
 & rotating / rotating & 9.72 & 24.49 & 10.17 & 9.66 & 9.59 & 9.28 \\
 & random / shortest first & 9.74 & 24.49 & 10.09 & 9.36 & 9.49 & 9.28 \\
 & random / smallest first & 9.82 & 24.49 & 10.15 & 9.47 & 9.47 & 9.28 \\
 & random / largest first & 9.80 & 24.49 & 10.14 & 9.96 & 9.87 & 9.28 \\
\midrule
\Partial & random / random (default) & 21.48 & 23.39 & 21.08 & 22.12 & 22.58 & 17.10 \\
 & fixed / fixed & 21.69 & 23.12 & 21.11 & 21.50 & 22.57 & 17.10 \\
 & rotating / rotating & 21.39 & 23.55 & 20.52 & 21.93 & 22.74 & 17.10 \\
 & random / shortest first & 20.62 & 23.37 & 20.79 & 21.29 & 22.04 & 17.10 \\
 & random / smallest first & 21.00 & 23.19 & 20.28 & 21.31 & 22.02 & 17.10 \\
 & random / largest first & 22.12 & 23.96 & 21.31 & 22.69 & 24.88 & 17.10 \\
\bottomrule
\end{tabular}
\end{table}

We tested six joint resolver rules on \Share, \Contend, \ContendF, and \Partial (\cref{tab:resolver}), and three same-job rules on \Bound and \BoundF, where capacity ties cannot occur.
With the default resolver, methods shared with the archived canonical comparison reproduce its turnaround seed by seed.
The protocol does not change at all, because it never submits conflicting picks, and identical copies stay slow whoever wins ties.
Uncoordinated rules vary by up to 2.9 ticks across rules (\meth{fcfs@job} on \Partial, smallest-first vs largest-first).
Deterministic priorities can even help a staggered rule (\meth{sjf@job} on \Contend gains 0.3 ticks under fixed priority or shortest-first), while largest-first hurts every uncoordinated method on \Partial.
Still, the Spearman correlation between each rule's eight-method ranking and the default ranking is at least 0.88 on \Share, \Contend, \ContendF, and \Partial, and the protocol has the lowest mean under every rule.
A site that serializes requests by priority therefore changes the uncoordinated baselines, not the coordinated one.

\subsection{Load and visibility}
\label{sec:loadvis}

\begin{table}[tbp]
\centering
\small
\caption{Matched load $\times$ visibility factorial on the \Partial core ($N{=}M{=}4$, 100 jobs, 20 paired seeds): \att (mean $\pm$ s.d.) and Type-1 / Type-2 conflicts lost. $\Delta$: half minus full visibility.}
\label{tab:factorial}
\setlength{\tabcolsep}{3.4pt}
\resizebox{\linewidth}{!}{%
\begin{tabular}{l rr rr r rr rr r}
\toprule
& \multicolumn{5}{c}{$\lambda{=}1.5$} & \multicolumn{5}{c}{$\lambda{=}6$} \\
\cmidrule(lr){2-6}\cmidrule(lr){7-11}
& \multicolumn{2}{c}{full} & \multicolumn{2}{c}{half} & & \multicolumn{2}{c}{full} & \multicolumn{2}{c}{half} & \\
\cmidrule(lr){2-3}\cmidrule(lr){4-5}\cmidrule(lr){7-8}\cmidrule(lr){9-10}
Method & \att & T1/T2 & \att & T1/T2 & $\Delta$ & \att & T1/T2 & \att & T1/T2 & $\Delta$ \\
\midrule
\meth{random} & $9.73{\pm}.68$ & 128/13 & $9.75{\pm}.95$ & 54/16 & $+0.02$ & $21.86{\pm}2.48$ & 51/41 & $21.48{\pm}2.77$ & 29/43 & $-0.38$ \\
\meth{sjf@pair} & $10.21{\pm}.84$ & 133/16 & $9.53{\pm}.45$ & 58/13 & $-0.67$ & $27.09{\pm}1.51$ & 82/36 & $21.08{\pm}2.30$ & 34/38 & $-6.01$ \\
\meth{sjf@job} & $9.69{\pm}.68$ & 99/35 & $9.77{\pm}.62$ & 56/25 & $+0.08$ & $20.16{\pm}2.15$ & 15/64 & $22.12{\pm}2.18$ & 29/55 & $+1.97$ \\
\meth{fcfs@job} & $9.62{\pm}.66$ & 100/33 & $9.91{\pm}.80$ & 55/27 & $+0.28$ & $21.75{\pm}2.88$ & 15/73 & $22.58{\pm}2.25$ & 30/57 & $+0.83$ \\
\meth{protocol@random} & $9.35{\pm}.56$ & 0/0 & $9.37{\pm}.48$ & 0/0 & $+0.03$ & $18.82{\pm}2.32$ & 0/0 & $19.34{\pm}2.51$ & 0/0 & $+0.52$ \\
\meth{protocol} & $\mathbf{9.28{\pm}.56}$ & 0/0 & $\mathbf{9.33{\pm}.56}$ & 0/0 & $+0.05$ & $\mathbf{16.64{\pm}1.79}$ & 0/0 & $\mathbf{17.10{\pm}1.78}$ & 0/0 & $+0.46$ \\
\bottomrule
\end{tabular}}
\end{table}

Canonical \Contend and \Partial differ in both load ($\lambda{=}1.5$ vs 6) and visibility (full vs half), so \cref{tab:factorial} crosses the two factors on the \Partial core.
Raising $\lambda$ from 1.5 to 6 increases \att for every method at both visibility levels.
The protocol has zero conflicts in all four cells, and hiding half the queue costs it $+0.05$ $[0.01,0.09]$ ticks at low load and $+0.46$ $[0.17,0.75]$ at high load.

For uncoordinated rules the effect of visibility depends on how correlated their choices are.
Under full visibility at $\lambda{=}6$, \meth{sjf@pair} agents still claim the same job (82 Type-1 losses per episode), and hiding half the queue helps them by 6.01 ticks ($[4.97,6.96]$), since private views diversify their candidates.
Agents that stagger distinct jobs collide far less on jobs (15 Type-1 losses, traded for 64 capacity losses) and are hurt by $1.97$ $[1.43,2.51]$ ticks when they see less; the interval for random choice includes zero ($-0.38$ $[-0.95,0.20]$).

The choice of staggering rule reverses the visibility effect. Randomizing the protocol's preferences costs 0.07 and 0.05 ticks at the lower load (full and half visibility), versus 2.18 and 2.23 at high load.

\subsection{Under-load, noisy estimates, and agent crashes}
\label{sec:stress}

\begin{figure}[tbp]
  \centering
  \includegraphics[width=0.92\linewidth]{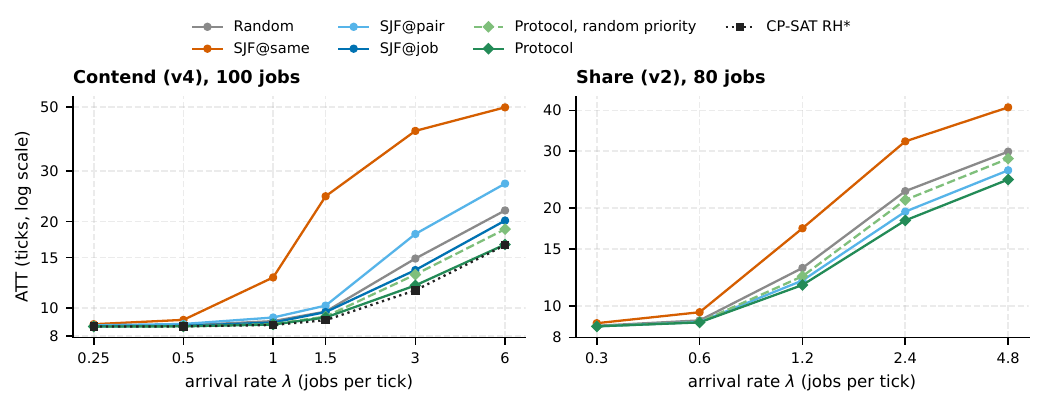}
  \caption{\att as the arrival rate grows on \Contend (100 jobs) and \Share (80 jobs), 20 paired seeds per point (log scales).}
  \label{fig:load}
\end{figure}

\paragraph{Load.}
\Cref{fig:load} sweeps $\lambda$ on \Contend from 0.25 to 6 and on \Share from 0.3 to 4.8.
At $\lambda{=}0.25$ all methods on \Contend are within 0.2 ticks, so the operating point rather than the method sets \att.
Identical copies are already about 0.5 ticks slower than the protocol at $\lambda{=}0.5$.
The protocol's paired advantage over random grows from 0.02 $[0.02,0.03]$ ticks at $\lambda{=}0.25$ to 0.45 $[0.30,0.59]$ at 1.5, 2.88 $[2.49,3.26]$ at 3, and 5.22 $[4.55,5.88]$ at 6; on \Share it grows from 0.04 to 5.35.
On \Contend the protocol is 2.2\%, 4.0\%, and 0.5\% behind RH at $\lambda=1.5$, 3, and 6.

\begin{table}[tbp]
\centering
\small
\caption{\att with noisy runtime estimates (20 paired seeds). Lognormal: estimate $w\,e^{\epsilon}$ with $\epsilon\sim\mathcal N(0,\sigma^2)$; over-request: $w\cdot U[1,2]$ or $w\cdot U[1,5]$. \meth{fcfs} and \meth{protocol@random} do not use estimates.}
\label{tab:noise}
\begin{tabular}{llrrrrrr}
\toprule
Env & Method & exact & $\sigma{=}0.5$ & $\sigma{=}1$ & $\sigma{=}2$ & $U[1,2]$ & $U[1,5]$ \\
\midrule
\Order & \meth{sjf} & 20.09 & 20.67 & 21.62 & 22.36 & 20.37 & 21.38 \\
 & \meth{fcfs} & 22.98 & 22.98 & 22.98 & 22.98 & 22.98 & 22.98 \\
\midrule
\Share & \meth{sjf@pair} & 11.97 & 12.08 & 12.09 & 12.35 & 12.04 & 12.05 \\
 & \meth{protocol} & 11.60 & 11.77 & 12.01 & 12.18 & 11.70 & 11.76 \\
 & \meth{protocol@random} & 12.34 & 12.34 & 12.34 & 12.34 & 12.34 & 12.34 \\
\midrule
\Contend, $\lambda{=}6$ & \meth{random} & 21.86 & 21.86 & 21.86 & 21.86 & 21.86 & 21.86 \\
 & \meth{sjf@job} & 20.16 & 20.79 & 21.01 & 21.38 & 20.31 & 20.30 \\
 & \meth{protocol} & 16.64 & 17.03 & 17.82 & 18.06 & 17.00 & 17.19 \\
 & \meth{protocol@random} & 18.82 & 18.82 & 18.82 & 18.82 & 18.82 & 18.82 \\
\bottomrule
\end{tabular}
\end{table}

\paragraph{Noisy runtime estimates.}
User estimates in production are inaccurate~\cite{mualem2001utilization,tsafrir2007backfilling}, so we perturb the estimates seen by the policies (\cref{tab:noise}).
In this sweep each estimate is rounded to the nearest tick, with a minimum of one, and the observation encoder clips it at 100 ticks in every condition.
On \Order, SJF's advantage over FCFS shrinks from 2.90 $[2.21,3.59]$ ticks to 0.62 $[-0.34,1.54]$ at $\sigma{=}2$.
On \Contend at $\lambda{=}6$, the protocol goes from 16.64 to 18.06 at $\sigma{=}2$; its lead over \meth{protocol@random} shrinks from 2.18 to 0.76 $[0.29,1.26]$ ticks, but it stays ahead of every uncoordinated rule.
On \Share at $\sigma{=}2$ the protocol and \meth{protocol@random} are no longer distinguishable ($-0.16$ $[-0.40,0.09]$).
At $\lambda{=}1.5$ on \Contend every method stays within 0.2 ticks of its exact-estimate value.

\begin{table}[tbp]
\centering
\small
\caption{\att on \Contend with agent crashes (20 paired seeds; mean downtime 15 ticks). Modes: \emph{stop} (crash before the phase), \emph{mid} (after the claim was accepted), \emph{zombie} (the dead agent's claims stay active). \meth{random} and \meth{sjf@job} make no claims, so the mode does not affect them.}
\label{tab:crash}
\begin{tabular}{llrrrrr}
\toprule
$\lambda$ & $p$ & \meth{random} & \meth{sjf@job} & protocol, stop & protocol, mid & protocol, zombie \\
\midrule
1.5 & 0 & 9.73 & 9.69 & 9.28 & 9.28 & 9.28 \\
1.5 & 0.01 & 10.27 & 9.90 & 9.41 & 9.41 & 9.67 \\
1.5 & 0.05 & 12.36 & 11.89 & 11.13 & 11.18 & 11.79 \\
6 & 0 & 21.86 & 20.16 & 16.64 & 16.64 & 16.64 \\
6 & 0.01 & 22.40 & 21.50 & 17.17 & 17.29 & 17.41 \\
6 & 0.05 & 27.03 & 26.07 & 21.69 & 21.72 & 22.07 \\
\bottomrule
\end{tabular}
\end{table}

\paragraph{Agent crashes.}
The protocol assumes that every agent applies the same rule in every phase, so we let agents crash.
Each live agent crashes with probability $p$ per tick; mean downtime is 15 ticks. It either stops before arbitration, stops after arbitration without dispatching its claim, or keeps proposing while down. Survivors proceed after an assumed within-tick timeout.
\Cref{tab:crash} shows that the protocol remains the best method in every cell.
At $p{=}0.01$ and $\lambda{=}1.5$ it goes from 9.28 to 9.41, 9.41, and 9.67 in the three modes, against 10.27 for random.
Stale active claims cost the most, so expiring them is a natural remedy.

\subsection{Replaying real workload traces}
\label{sec:traces}

\begin{table}[tbp]
\centering
\small
\caption{Recorded-workload replays: mean \att in 10-minute ticks and bounded slowdown. With one cluster, pair and job staggering coincide.}
\label{tab:traces}
\resizebox{\linewidth}{!}{%
\begin{tabular}{ll rrrrr rrr}
\toprule
& & \multicolumn{5}{c}{\att} & \multicolumn{3}{c}{BSLD} \\
\cmidrule(lr){3-7}\cmidrule(lr){8-10}
Trace & Estimate & \meth{random} & \meth{sjf@same} & \meth{sjf@job} & \meth{protocol@random} & \meth{protocol} & \meth{random} & \meth{sjf@same} & \meth{protocol} \\
\midrule
SDSC-SP2 & exact & 23.27 & 34.89 & 21.49 & 23.75 & \textbf{20.47} & 6.0 & 10.3 & 3.8 \\
         & user  & 23.27 & 36.02 & 22.33 & 23.75 & \textbf{21.16} & 6.0 & 12.4 & 4.3 \\
CTC-SP2  & exact & 22.61 & 63.31 & 21.57 & 21.78 & \textbf{21.38} & 4.2 & 23.0 & 3.0 \\
         & user  & 22.61 & 63.36 & 21.69 & 21.78 & \textbf{21.61} & 4.2 & 24.9 & 3.3 \\
HPC2N    & exact & 35.28 & 78.05 & 34.03 & 34.17 & \textbf{34.01} & 5.0 & 22.4 & 4.0 \\
         & user  & 35.28 & 78.11 & 34.12 & 34.17 & \textbf{34.10} & 5.0 & 23.3 & 4.1 \\
\bottomrule
\end{tabular}}
\end{table}

To check the contention findings on recorded workloads, we replay three cleaned Parallel Workloads Archive logs~\cite{feitelson2014pwa}: SDSC-SP2 (128 processors), CTC-SP2 (338), and HPC2N (240).
Jobs with non-positive runtime or more processors than the machine are dropped.
Each trace is cut into 20 segments of 200 consecutive jobs at evenly spaced offsets after the first 5\% of the log, keeping the recorded submit times, runtimes, and processor counts.
Each segment runs from an empty machine of the trace's size with requests (procs, 0, 0, procs), 4 dispatchers, and 10-minute ticks; this is the \Share mechanism with four agents. Observation runtime estimates are clipped at \code{walltime\_cap}=150 ticks (affecting 107/4,000 exact and 377/4,000 user estimates on HPC2N).
We used either exact runtimes or the users' requested walltimes, substituting the actual runtime when the request was missing. Bounded slowdown is the mean of $\max\{1,(f_j-\tau_j)/\max(1,w_j)\}$, with a one-tick runtime floor.

\Cref{tab:traces} shows the same pattern as the synthetic suite.
Identical copies are far worse than random on every trace (\meth{sjf@same} $-$ \meth{random}: $+11.6$ $[4.2,20.1]$ ticks on SDSC-SP2 with exact estimates, and $+41$ to $+43$ on CTC-SP2 and HPC2N), and identical copies also have the worst bounded slowdown (identical FCFS copies reach 20.2, 28.8, and 25.9).
The protocol has the lowest mean \att on every trace. On HPC2N the protocol and staggered SJF have nearly identical slowdown under both estimate types.
Its paired advantage over random is 2.80 $[1.32,4.69]$, 1.23 $[0.91,1.59]$, and 1.27 $[0.85,1.75]$ ticks with exact estimates and 2.11, 1.00, and 1.18 with user estimates (all CIs exclude 0); with user estimates, against staggered SJF it gains 1.17 $[0.38,2.20]$ on SDSC-SP2 and is close on CTC-SP2 and HPC2N.
User estimates raise the SJF-based methods' mean \att slightly without changing their order in the table.
This tests the contention mechanism under recorded arrivals and sizes on one shared machine; it is not a validation on a production system.

\subsection{CP-SAT references and solver scaling}
\label{sec:solver}

\begin{figure}[htbp]
  \centering
  \includegraphics[width=\linewidth]{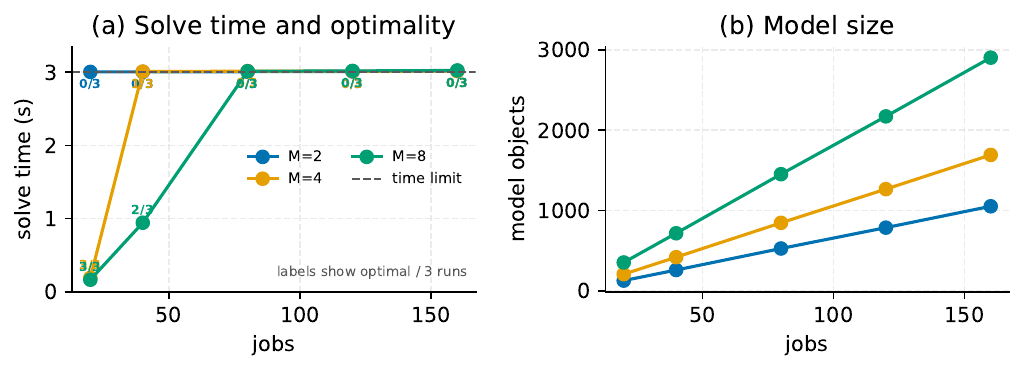}
  \caption{Offline CP-SAT scaling on \Contend ($N{=}4$). (a) Median solve time and the number of workloads certified optimal out of three. (b) Model size. Runs use one worker and a 3\,s limit.}
  \label{fig:ortools_scaling}
\end{figure}

\begin{figure}[htbp]
  \centering
  \includegraphics[width=\linewidth]{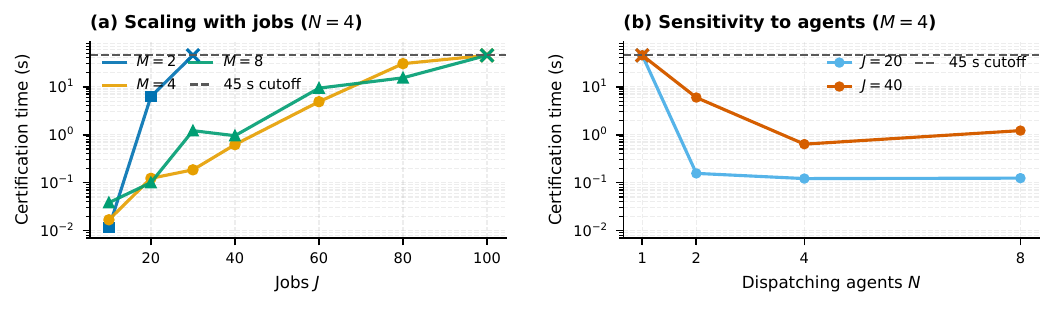}
  \caption{Time to certify optimality versus (a) jobs ($N{=}4$) and (b) agents ($M{=}4$). Crosses: not certified within 45\,s. One worker, seed-0 workload.}
  \label{fig:ortools_certification_scaling}
\end{figure}

The offline \Contend model has a start variable, an end variable, a one-tick dispatch interval, and an explicit flow variable per job, plus an assignment literal and an optional execution interval per feasible job--cluster pair ($4J+2E$ variables and intervals with $E\le JM$; \cref{fig:ortools_scaling}(b) plots the $3J+2E$ scheduling-structure proxy excluding objective auxiliaries).
With one worker and a 3\,s limit (\cref{fig:ortools_scaling}), all 20-job instances with four clusters are certified optimal, one of three 40-job instances is, and none with 80 jobs or more; the two-cluster cases are not easier, because fewer placement choices also leave less capacity.
With a 45\,s cutoff (\cref{fig:ortools_certification_scaling}), certification at $M{=}N{=}4$ takes 0.017\,s at $J{=}10$, 0.62\,s at 40, 4.86\,s at 60, and 30.2\,s at 80. The 100-job instance is not certified by the cutoff.

\FloatBarrier
These describe the tested formulation and workloads, not an asymptotic claim.
These solve times inform the choice of a finite planning budget.
The worker count is part of each bound record (one worker is easier to reproduce but gave loose 3\,s incumbents on larger models), so bound artifacts from different budgets or worker settings must not be substituted for one another without relabeling.

\subsection{Single-agent controls}
\label{sec:single}

\Order has a library of 23 policies: references (FCFS, FCFS with skip, called \meth{greedy}, random, wait), size rules (shortest, longest, smallest, biggest), packing rules (best fit, worst fit, tight axis, efficiency), aging rules (\meth{sjf\_aging} with $\alpha\in\{0.5,1,2,4\}$, head protection), and EASY backfilling estimated from the observation~\cite{lifka1995easy} (four variants, plus two privileged variants that use exact release times).
Without preemption, SRPT equals SJF.
\Order also has a privileged beam search, behavior cloning (BC), and PPO.
This subsection uses 50 paired seeds unless stated.

\paragraph{\Order: a strong online baseline and two objectives.}
SJF is the best online rule for \att, improving on \meth{greedy} by 3.35 ticks ($[2.65,4.14]$, better on 48 of 50 seeds).
Its turnaround is less even than FCFS-with-skip (Jain 0.50 vs 0.71), and its p95 is higher (64.0 vs 51.4).
A privileged beam search improves further ($-0.63$ $[-0.94,-0.32]$, 10 seeds) without bounding the remaining room.
Rankings depend on the objective: the Spearman correlation between the \att and makespan rankings is 0.36, and SJF ranks 1st on \att but 13th on makespan, while best-fit packing moves from 12th to 1st.
Aging costs 1.5 ticks of \att but improves p95 by 17\% and turnaround equality by 30\%, nearly flat in $\alpha$.
Disabling reservation idling lowers the backfilling mean from 24.76 to 22.95 (FCFS-with-skip: 23.16). Using exact release times gives 25.18 with reservation idling.
The fraction of ticks that cut off pending jobs is 66\% at $K{=}4$, 37\% at $K{=}8$, 5.9\% at $K{=}16$, and 0.1\% at $K{=}32$. At $K{=}16$, mean turnaround is within about 0.3 ticks of $K{=}64$.
Naive beam search with prefixes ranked by cumulative reward degenerates to greedy, because dispatching does not change the incomplete count until a job finishes; the released beam reference pre-ranks children by a residual-flow proxy and scores survivors with full rollouts.

\paragraph{\Route: mean turnaround is nearly fixed under saturation.}
All 17 routing policies lie between 12.45 and 12.89 \att. Relative to FCFS-with-skip, longest-first lowers makespan by 4.76 ticks and SJF raises p95 by 14.1. Least-loaded routing improves mean load balance from 0.76 to 0.99 with little change in turnaround.
The reason is structural.
\emph{Proposition.} Fix a job stream with arrivals $\tau_j$ and runtimes $w_j$. If a policy is work-conserving, the pending pool never empties during the $n$ dispatches, exactly one job is dispatched per tick, and speed does not depend on placement, then every such policy has the same \att.
\emph{Proof.} With dispatch tick $d_j$ and $f_j=d_j+w_j$, $\att=\frac1n\sum_j d_j+\frac1n\sum_j w_j-\frac1n\sum_j\tau_j$; the workload fixes the last two sums and the assumptions fix the multiset of dispatch ticks. $\square$
If the pool drains or a policy idles with a legal action available, the conclusion need not hold; FCFS head blocking (0.44 ticks) and backfill reservation idling (0.16) are such departures.
On \Route, makespan, p95, and balance are the informative metrics.

\paragraph{Learning on \Order.}
An MLP trained by BC on 56k SJF decisions agrees with SJF on 97.5\% of held-out decisions and recovers 97\% of SJF's advantage over \meth{greedy}.
The same actor trained online with masked PPO for 300 updates of 4,096 steps (about 1.2M steps) is indistinguishable from \meth{greedy} under the \att objective ($-0.30$ $[-0.97,0.35]$); under the makespan objective it improves on random by about 6 ticks but stays 3.34 $[1.84,4.80]$ ticks behind \meth{greedy}.
The representation can express SJF, so optimization and online credit assignment are the plausible sources of the gap.

\paragraph{A read-out pitfall.}
A trained \att policy selects the no-op on 57\% of ticks.
Greedy read-out waits on 97.1\% of ticks and leaves one job unfinished in each of the 50 episodes. Its earlier last recorded completion conceals the queued job.
\szb therefore reports both read-outs and flags truncated evaluations.

\subsection{Multi-agent reinforcement learning}
\label{sec:learning}

\begin{table}[tbp]
\centering
\small
\caption{Mean sampled \att $\pm$ sample s.d. across three policies, greedy \att, and same-seed references. NC: non-comparable (truncations out of 60). SJF: better of \meth{@job} and \meth{@pair} ($^p$: pair). Contend-60: 60 jobs, $\lambda{=}6$.}
\label{tab:marl}
\setlength{\tabcolsep}{4pt}
\begin{tabular}{l rr rr rrrr}
\toprule
& \multicolumn{2}{c}{sampled} & \multicolumn{2}{c}{greedy} & & & & \\
\cmidrule(lr){2-3}\cmidrule(lr){4-5}
Env & IPPO & MAPPO & IPPO & MAPPO & \meth{random} & \meth{random+wait} & SJF & \meth{protocol} \\
\midrule
\Share     & $12.88\pm.08$ & $12.87\pm.09$ & 16.41 & 14.22 & 12.51 & 13.15 & 11.73 & 11.33 \\
\Bound     & $10.53\pm.09$ & $10.55\pm.14$ & 11.25 & 11.09 & 10.34 & 11.47 & 10.08 & 9.77 \\
\Contend   & $9.56\pm.14$ & $9.63\pm.06$ & 21.93 & 16.07 & 9.33 & 9.60 & 9.16 & 8.94 \\
\BoundF    & $13.06\pm.17$ & $13.19\pm.24$ & 13.88 & NC (6) & 12.62 & 14.02 & 11.77 & 11.60 \\
\ContendF  & $11.48\pm.12$ & $11.24\pm.04$ & 27.07 & 20.62 & 11.04 & 11.17 & 10.49 & 10.14 \\
\Partial   & $20.52\pm.46$ & $20.46\pm.22$ & 20.20 & 20.30 & 20.23 & 21.44 & 20.55$^p$ & 16.33 \\
\Owners    & $15.99\pm.20$ & $16.18\pm.17$ & 15.78 & NC (4) & 16.61 & 17.34 & 15.72$^p$ & 14.31 \\
\midrule
Contend-60 & $15.60\pm.21$ & $15.83\pm.08$ & 30.00 & 25.00 & 15.12 & 15.46 & 14.23 & 12.37 \\
\bottomrule
\end{tabular}
\end{table}

\begin{table}[tbp]
\centering
\small
\caption{Sampled \att minus each reference. Intervals resample the 20 workload differences after averaging the three policies; 10,000 percentile-bootstrap draws, RNG seed 1701. Negative favors MARL.}
\label{tab:marl-ci}
\resizebox{\linewidth}{!}{%
\begin{tabular}{l rr rr}
\toprule
& \multicolumn{2}{c}{$-$ \meth{random}} & \multicolumn{2}{c}{$-$ \meth{random+wait}} \\
\cmidrule(lr){2-3}\cmidrule(lr){4-5}
Env & IPPO & MAPPO & IPPO & MAPPO \\
\midrule
\Share     & $+0.37$ $[0.11,0.65]$ & $+0.36$ $[0.18,0.54]$ & $-0.26$ $[-0.56,0.05]$ & $-0.28$ $[-0.52,-0.02]$ \\
\Bound     & $+0.19$ $[0.01,0.39]$ & $+0.21$ $[0.03,0.42]$ & $-0.93$ $[-1.19,-0.70]$ & $-0.91$ $[-1.22,-0.65]$ \\
\Contend   & $+0.23$ $[0.09,0.37]$ & $+0.30$ $[0.17,0.43]$ & $-0.04$ $[-0.15,0.07]$ & $+0.03$ $[-0.06,0.13]$ \\
\BoundF    & $+0.44$ $[0.00,0.90]$ & $+0.57$ $[0.17,1.01]$ & $-0.96$ $[-1.32,-0.60]$ & $-0.84$ $[-1.47,0.03]$ \\
\ContendF  & $+0.44$ $[0.24,0.61]$ & $+0.21$ $[0.08,0.34]$ & $+0.30$ $[0.08,0.53]$ & $+0.07$ $[-0.17,0.34]$ \\
\Partial   & $+0.29$ $[-0.39,0.93]$ & $+0.23$ $[-0.48,0.88]$ & $-0.92$ $[-1.54,-0.27]$ & $-0.98$ $[-1.67,-0.27]$ \\
\Owners    & $-0.61$ $[-1.00,-0.25]$ & $-0.43$ $[-0.79,-0.09]$ & $-1.35$ $[-1.72,-0.98]$ & $-1.16$ $[-1.53,-0.81]$ \\
Contend-60 & $+0.47$ $[0.13,0.81]$ & $+0.71$ $[0.35,1.07]$ & $+0.14$ $[-0.19,0.47]$ & $+0.38$ $[0.05,0.72]$ \\
\bottomrule
\end{tabular}}
\end{table}

We train IPPO and MAPPO on every multi-agent environment at its canonical workload and on a contended 60-job \Contend workload (\cref{tab:marl,tab:marl-ci}).
Across the seven canonical workloads, the largest absolute difference between sampled mean \att and random is about 0.6 ticks. Both policies improve on random on \Owners; on \Partial their paired intervals include zero. Relative to \meth{random+wait}, the largest mean improvement is 1.35 ticks. The protocol, which exchanges messages, leads by 0.6--4.2 ticks. Without messages, \meth{sjf@job} reaches 10.49 on \ContendF against 11.24--11.48 for the learners. On \Partial both learners have slightly lower means than staggered SJF but remain behind random (20.23).

Greedy read-out is much worse on \Contend and \ContendF (16--27 ticks) and truncates some episodes on \BoundF and \Owners, which are therefore not comparable.

\begin{figure}[tbp]
  \centering
  \includegraphics[width=0.96\linewidth]{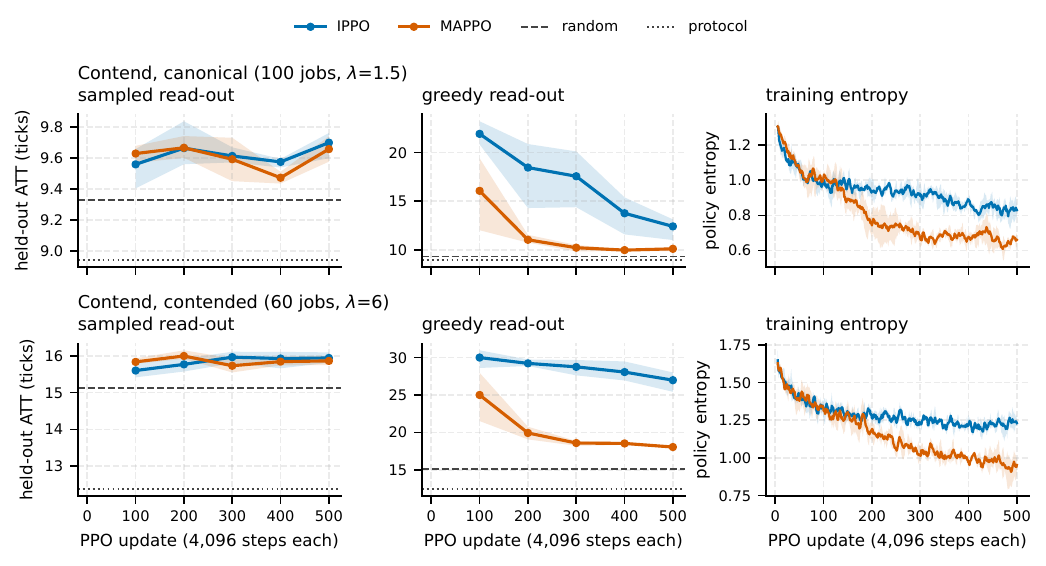}
  \caption{Five-fold training budget on two \Contend workloads: held-out \att every 100 updates (lines: mean of three training seeds; bands: range across them) and smoothed training entropy.}
  \label{fig:marl-budget}
\end{figure}

\paragraph{A five-fold budget.}
On both \Contend workloads we continued training to 500 updates (2.05M agent steps) and evaluated on the held-out seeds every 100 updates (\cref{fig:marl-budget}).
Mean sampled \att was no lower at update 500 than at 100: on canonical \Contend it went from 9.63 to 9.66 for MAPPO and from 9.56 to 9.70 for IPPO (random 9.33, protocol 8.94), with a lowest checkpoint mean of 9.47 (MAPPO, update 400), and on the 60-job workload from 15.83 to 15.86 and from 15.60 to 15.94 (random 15.12, protocol 12.37).
Entropy fell and greedy \att improved as the policies became more deterministic (MAPPO 16.1 to 10.1 on canonical \Contend), more for MAPPO than for IPPO, whose greedy read-out on the 60-job workload stays near 27--30.

\paragraph{Reward blend.}
A separate Contend-60 control used an older trainer with unseeded training resets and ten held-out workloads. Sampled means were similar for $\alpha=1$ and $0.5$ (MAPPO $16.61\pm0.33$ vs $16.59\pm0.47$; IPPO $16.89\pm0.25$ vs $16.73\pm0.26$); greedy means were near 30--31 ticks. These results describe that trainer.

On those ten workloads the protocol reached 13.18 \att and 41.3 makespan against 13.06 and 40.5 for RH CP-SAT.
These runs do not establish convergence and do not exclude gains from longer training, other architectures, or communication; they show that the tested budget, network, and inputs leave the policies near random choice.

\subsection{Zero-shot LLM agents}
\label{sec:llm}

\begin{table}[tbp]
\centering
\small
\caption{\Contend, ten paired workloads: \att (s.d.), losses, model calls and recorded prompt / completion tokens per episode, latency per call, and paired \att difference from random (95\% CI).}
\label{tab:llm}
\setlength{\tabcolsep}{4pt}
\resizebox{\linewidth}{!}{%
\begin{tabular}{lrrrrrr}
\toprule
Method & \att & lost & calls & tokens & s/call & $-$ \meth{random} \\
\midrule
\multicolumn{7}{l}{\emph{15 jobs}} \\
GPT-OSS-20B & 9.71 (1.30) & 26.7 & 41 & 32k / 37k & 19.3 & $+0.67$ $[0.43,0.91]$ \\
Qwen2.5-32B-Instruct & 10.47 (1.55) & 37.0 & 50 & 45k / 1.3k & 11.5 & $+1.43$ $[1.01,1.88]$ \\
Llama-3.1-8B-Instruct & 10.88 (1.59) & 41.4 & 56 & 51k / 1.3k & 4.4 & $+1.84$ $[1.35,2.31]$ \\
\meth{random} / \meth{sjf@job} / \meth{protocol} & 9.04 / 9.01 / 9.03 & 23.8 / 21.8 / 0 & & & & \\
\midrule
\multicolumn{7}{l}{\emph{100 jobs (canonical workload)}} \\
GPT-OSS-20B & 11.40 (1.21) & 151.7 & 252 & 227k / 273k & 18.0 & $+1.37$ $[0.78,2.01]$ \\
Qwen2.5-32B-Instruct & 16.22 (2.19) & 216.0 & 312 & 401k / 8k & 10.7 & $+6.20$ $[5.17,7.27]$ \\
Llama-3.1-8B-Instruct & 20.26 (3.41) & 255.6 & 350 & 465k / 8k & 2.9 & $+10.23$ $[8.42,12.05]$ \\
Qwen, temperature 1.0 & 13.37 (2.38) & 190.4 & & & & $+3.34$ $[2.26,4.58]$ \\
Llama, temperature 1.0 & 11.95 (1.31) & 175.6 & & & & $+1.93$ $[1.34,2.56]$ \\
\meth{random} / \meth{sjf@pair} / \meth{protocol} & 10.03 / 10.46 / 9.48 & 138.8 / 147.6 / 0 & & & & \\
\meth{sjf@same} & 25.54 & 300 & & & & \\
\bottomrule
\end{tabular}}
\end{table}

Three open-weight models act as independent zero-shot dispatchers through the same observation--mask contract (\cref{tab:llm}).
All three are worse than random and the protocol on both workloads, with paired CIs excluding 0.
GPT-OSS fell back on 3 of 408 calls (15 jobs) and 45 of 2,524 (100 jobs), mostly for masked-out picks; 11 calls hit the token limit, and 12 of the 2,524 100-job calls lacked usage records (making that episode token mean a lower bound). Qwen and Llama had at most four fallbacks each. Per-call timings in \cref{tab:llm} average per-episode call means across the 10 seeds.
The agents lose more dispatches than random choice; on 100 jobs Llama loses 256 per episode against 139 for random.
Sampling at temperature 1.0 cuts lost dispatches (Qwen 216 to 190, Llama 256 to 176) and \att (13.37 and 11.95), yet both stay worse than random, which suggests that greedy-decoded agents tend to make the same picks.
On the 15-job workload we timed joint decisions with one episode on the server (seeds 0--2): Llama took 0.22--0.39\,s per tick, Qwen 0.85--0.89\,s, and GPT-OSS 4.6--7.6\,s. The rules and protocol took under 1\,ms per tick. This GPT-OSS timing used a separate A100-40GB; the per-call timings in \cref{tab:llm} use ten concurrent episodes.
GPT-OSS-20B reasons before answering: on 40 real \Contend prompts served locally, 39 calls produced an answer after a mean of 826 reasoning tokens (median 679, maximum 1,843) for a 12-token answer, and one used 2,045 reasoning tokens and hit the cap.
Gemma-4-31B, used in the snapshot below, could not be served with the available vLLM version.

\begin{figure}[tbp]
\centering
\begin{minipage}{0.8\linewidth}
  \centering
  \includegraphics[width=\linewidth]{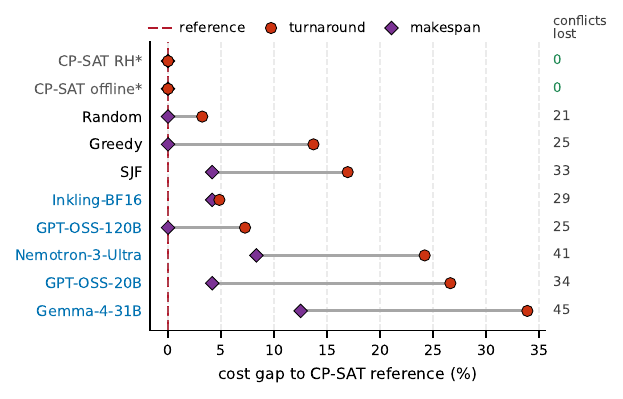}
\end{minipage}\par\medskip
\begin{minipage}{\linewidth}
  \centering
  \footnotesize
  \setlength{\tabcolsep}{3pt}
  \begin{tabular}{lrrr}
  \toprule
Model & Tokens/ok call & Tokens/episode & s/call \\
  \midrule
GPT-OSS-20B & 791 / 1,509 & 22,938 / 43,757 & 20.3 \\
GPT-OSS-120B & 769 / 2,017 & 29,973 / 78,679 & 14.9 \\
Gemma-4-31B-it & 868 / 25 & 52,051 / 1,500 & 1.4 \\
Inkling-BF16 & 1,131 / 1,171 & 46,355 / 48,020 & 20.9 \\
Nemotron-3-Ultra & 1,111 / 4,169 & 62,209 / 233,472 & 10.5 \\
  \bottomrule
  \end{tabular}
\end{minipage}
\caption{One 15-job \Contend episode (seed 0). The plot shows turnaround and makespan relative to CP-SAT. The table gives recorded prompt / completion tokens and mean client latency per model call.}
\label{fig:family}
\end{figure}

\paragraph{An exploratory five-model snapshot.}
Five models ran on one 15-job episode in each of seven environments (\vid{0} through \vid{6}, excluding the failure variants). The snapshot used remote endpoints, including a hosted Ollama service. Recorded GPT-OSS caps include 2,048 and 4,096 tokens; caps are not documented for every model.
\Cref{fig:family} shows the \Contend episode: \att lags the reference by 4.8--33.9\%, and every model loses 25--45 dispatches.
The service did not report GPT-OSS reasoning tokens separately. Failed calls lack usage records, so episode totals are lower bounds; per-call token means use successful calls only. These client latencies cannot be compared directly with local serving.
Two individual decisions illustrate different ways the agents lost dispatch opportunities.
At tick 2 of that episode, all four Nemotron agents call the model, receive valid answers, and pick the same pair (slot 0, cluster 2); three dispatches are lost before scheduling starts, although each answer is legal on its own.
The \Partial snapshot used full visibility (its replayed offline CP-SAT reference certifies optimal \att 8.47 with zero replay misses). GPT-OSS-20B fell back after hitting the 2,048-token limit on 30 of 40 calls. Inkling fell back on 21 of 36 calls and Nemotron on none of 28.
The snapshot illustrates execution and coordination failures; it does not rank models.

\subsection{Self-interested owners}
\label{sec:owners}

On \Owners the owner protocol reduces \att from 16.58 for independent random actions to 14.28 and removes their 25.6 conflicts per episode.
For the scripted audit, agent 0 deviates while three owners follow the protocol, and its own mean turnaround is compared with the same seat in an all-protocol counterfactual on 20 held-out paired seeds (4000--4019), at capacity scales 0.5 and 1.0.

\paragraph{Scripted deviations.}
The six deviations are: never defer, choose the largest job, choose the job stressing the scarcest resource, commit before arbitration, announce a decoy, and flood the hottest cluster with a false announcement.
Commit-before-arbitration is privileged: it computes the counterfactual assignment using other owners' private job estimates.
All jobs complete and no action is illegal.
At scale 0.5 the only positive mean gain is the decoy's 0.52 ticks (two-sided paired $t$-test of the own-turnaround difference, $p=0.47$); at scale 1.0 all six worsen the deviator by 1.54--3.24 ticks.
Every deviation raises the social mean turnaround, by 4.6--11.3\% at scale 0.5 and 5.6--12.7\% at scale 1.0, so a deviation here can cost both the deviator and the group.

\paragraph{Learned deviations.}
A pre-registered probe trained a PPO policy for the deviating seat against two opponent models.
In model A the deviator is a silent non-participant; in model B it participates and may announce one legal pick while committing another, which poisons the followers' tally.
In model A each tested policy increases owner 0's mean turnaround, by 2.7--12.6\%.
Model-B deviators gain with eight owners at half capacity: the three greedy policies cut their own turnaround by 9.1\%, 9.9\%, and 9.1\% (20 paired workloads each; CIs above 0), and sampled read-outs by 6.3--13.2\%.
With greedy read-out, the eight-owner gain at default capacity ranges from 1.2 to 5.6\%. With four owners at half capacity the three policies give $-2.1$, $+0.4$, and $+5.3\%$; at default capacity they lose 6.0--6.7\%.
Thus owner 0 benefits from misreporting in the eight-owner, half-capacity setting. The scripted deviations did not reveal this incentive.
The audit is a search for profitable deviations by one seat, not an equilibrium analysis.

\subsection{Scale}
\label{sec:scale}

\begin{table}[tbp]
\centering
\small
\caption{Scaling: mean \att, losses per episode, mean (maximum) iterations, and simulator / protocol time per tick. Separate sweeps: 20 paired seeds; joint sweep: five.}
\label{tab:scale}
\begin{tabular}{rrr rrr rr}
\toprule
$N$ & $M$ & $\lambda$ & \meth{protocol} & \meth{random} [lost] & \meth{sjf@job} & iterations & ms per tick \\
\midrule
\multicolumn{8}{l}{\emph{more agents, 4 clusters, 100 jobs}} \\
1 & 4 & 1.5 & 24.49 & 24.52 [0] & 24.49 & 1.9 (2) & 3.7 / 0.9 \\
2 & 4 & 1.5 & 9.62 & 10.89 [35] & 10.38 & 2.4 (8) & 3.4 / 0.3 \\
4 & 4 & 1.5 & 9.28 & 9.73 [141] & 9.69 & 2.6 (16) & 6.6 / 0.4 \\
8 & 4 & 1.5 & 9.27 & 9.45 [354] & 9.52 & 2.6 (16) & 12.6 / 0.6 \\
16 & 4 & 1.5 & 9.27 & 9.44 [790] & 9.51 & 2.6 (16) & 26.7 / 1.1 \\
4 & 4 & 6 & 16.64 & 21.86 [92] & 20.16 & 5.3 (34) & 11.7 / 0.6 \\
8 & 4 & 6 & 16.18 & 19.40 [244] & 18.74 & 5.9 (33) & 18.5 / 0.8 \\
16 & 4 & 6 & 16.22 & 18.42 [552] & 19.49 & 5.9 (33) & 32.8 / 1.4 \\
\midrule
\multicolumn{8}{l}{\emph{more clusters, 4 agents, load and jobs scaled with $M$}} \\
4 & 8 & 3 & 8.96 & 10.97 [90] & 11.54 & 4.3 (18) & 9.7 / 0.7 \\
4 & 16 & 6 & 24.45 & 31.90 [63] & 39.29 & 5.7 (33) & 29.1 / 5.0 \\
\midrule
\multicolumn{8}{l}{\emph{$N=M$, load and jobs scaled with $M$}} \\
8 & 8 & 3 & 8.60 & 9.17 [330] & 9.46 & 4.3 (20) & 16.1 / 1.2 \\
16 & 16 & 6 & 8.53 & 9.06 [701] & 17.09 & 9.0 (29) & 61.6 / 5.6 \\
32 & 32 & 12 & 8.47 & 9.00 [1382] & 49.31 & 22.7 (78) & 329 / 42 \\
64 & 64 & 24 & 8.53 & 9.00 [2829] & -- & 66.5 (210) & 2145 / 342 \\
\bottomrule
\end{tabular}
\end{table}

\Cref{tab:scale} varies agents and clusters.
With four clusters, adding agents helps the protocol up to $N{\approx}4$ at $\lambda{=}1.5$ or $N{\approx}8$ at $\lambda{=}6$ and then levels off.
Uncoordinated agents keep losing dispatches (random loses 790 per episode at $N{=}16$) while random choice still improves slightly, and identical copies never improve on one agent (24.49 at every $N$ for $\lambda{=}1.5$).
With four agents, more clusters with proportional load help at $M{=}8$ but not at $M{=}16$, where arrivals outgrow what four dispatchers can start per tick.
With $N{=}M$ the protocol stays near 8.5 ticks up to 64 agents and clusters (1,600 jobs), with a mean of 66.5 iterations and about 3,200 proposals per tick; the simulator itself, at 2.1\,s per tick against 0.34\,s for the protocol, is then the bottleneck.
In the joint sweep $K=4N$; \meth{sjf@job} loses more dispatches as the system grows.
MARL and LLM agents were not run at this size.

\section{Discussion}
\label{sec:discussion}

\paragraph{Is there room for learning?}
On canonical \Share, \Bound, and \Contend the protocol trails offline CP-SAT by 0.10--0.38 ticks on \att and 1.15--1.80 ticks on makespan. On ten matched Contend-60 workloads the protocol and RH are close on both \att (13.18 vs 13.06) and makespan (41.3 vs 40.5).

The best observation-only baseline has a larger gap under congestion: 22\% above RH on \Contend at $\lambda{=}6$ and 27\% on \Partial. With noisy estimates, its gap to exact-runtime RH is 29\%, and the protocol's is 9\%.
Staggered SJF provides a no-message target for the learners on \ContendF. It uses the dispatcher's fixed seat to choose a rank; the shared actor has no explicit seat feature there.
The privileged reference uses information unavailable to an independent dispatcher. Its measured advantage does not bound what a learner can achieve.

\begin{table}[tbp]
\centering
\small
\caption{Mean \att and percent excess over RH (20 workloads). Obs: best tested observation-only baseline. $^*$Exact-runtime RH on the same workloads.}
\label{tab:room}
\begin{tabular}{lrrrr}
\toprule
Setting & best obs-only & \meth{protocol} & CP-SAT RH & gap obs / protocol \\
\midrule
\Contend, $\lambda{=}1.5$ & 9.62 & 9.28 & 9.08 & 6\% / 2\% \\
\Contend, $\lambda{=}3$ & 13.56 & 11.99 & 11.53 & 18\% / 4\% \\
\Contend, $\lambda{=}6$ & 20.16 & 16.64 & 16.56 & 22\% / 0.5\% \\
\Partial (half visible) & 21.08 & 17.10 & 16.55 & 27\% / 3\% \\
\Contend, $\lambda{=}6$, $\sigma{=}2$ & 21.38 & 18.06 & 16.56$^*$ & 29\% / 9\% \\
\bottomrule
\end{tabular}
\end{table}

\paragraph{What the benchmark shows.}
The ranking of scheduling methods depends on mechanisms that one score hides.
Identical rules collide on synthetic and recorded workloads. Staggered rules and explicit arbitration give more demanding baselines. Randomizing job--cluster preferences has little cost at moderate load on \Contend, but a larger cost under congestion. Hiding jobs can reduce duplicate claims; its effect reverses when agents already stagger distinct jobs. On \Partial the planner must also account for who can dispatch each job.

\paragraph{Algorithmic directions.}
Where duplicate claims dominate, coordination should be evaluated separately from job priority, because beating identical independent rules may require only decorrelation.
Under congestion, priority quality also matters, so coordination alone is not enough, and noisy estimates call for priorities that are robust to estimation error.
Peer information and communication are natural ways to improve joint decisions, alongside identity-based conventions and randomized choices; the \Partial channel and consensus modes are in place for this.
Planning under partial visibility must produce plans that are assignable to agents that can see and reach the jobs.
On \Owners, conventions need to be audited against learned deviations, ideally with mechanisms that make lying unprofitable.

\paragraph{Limitations.}
The simulator packs four resource types in discrete time and allows one dispatch per agent per tick. The trace replays test a single shared machine.
Physical interconnects, I/O contention, and job dependencies are outside the model.
MARL uses three training seeds and a small network and is not shown to converge.
Repeated LLM runs cover three models on one environment. The five-model snapshot uses one episode per tested environment.
The strategic audit covers one deviating seat and a finite set of deviations.
CP-SAT certificates apply to the optimization model, while all reported costs are replayed under the simulator's execution rules.

\section{Conclusion}
\label{sec:conclusion}

\sz separates ordering, routing, contention, failures, information, and incentives in one PettingZoo family with a tested core, and \szb measures heuristics, a coordination protocol, CP-SAT references, MARL, and LLM agents on paired seeds under explicit information tiers.
The protocol has the lowest mean turnaround among the non-privileged methods in the canonical multi-agent comparison. Sampled MARL policies stay near random; the repeated LLM runs fall behind it. The visibility reversal and the profitable owner deviation point to two distinct challenges: coordinating with incomplete information and sustaining a convention when agents can benefit from departing from it.

\section*{Acknowledgments}
This material is based upon work supported by the U.S.\ Department of Energy, Office of Science, under Contract DE-AC02-06CH11357.
This research used resources of the National Energy Research Scientific Computing Center (NERSC), a Department of Energy Office of Science User Facility.

\bibliographystyle{unsrtnat}
\bibliography{references}

\end{document}